\documentclass[aps,prl,reprint,superscriptaddress]{revtex4-2}
\usepackage{graphicx}
\usepackage{dcolumn}%
\usepackage{bm}%
\usepackage{braket}
\usepackage{amsmath}
\usepackage{xcolor}
\usepackage{tikz}
\usepackage{mathtools}
\usepackage{subcaption}
\usepackage{verbatim}
\usepackage{hyperref}
\usetikzlibrary{calc,arrows.meta,decorations.markings}
\usepackage{stix}

\definecolor{AlgBlue}{RGB}{55,130,220}
\definecolor{ModRed}{RGB}{240,105,105}
\definecolor{PredOrange}{RGB}{220,125,45}
\definecolor{ExactBlue}{RGB}{40,90,185}
\definecolor{DarkGray}{RGB}{65,65,65}

\tikzset{
  algebra/.style={draw=AlgBlue,line width=1.15pt,line cap=round,line join=round},
  module/.style={draw=ModRed,line width=1.15pt,line cap=round,line join=round},
  channel/.style={font=\scriptsize,inner sep=0.8pt,text=AlgBlue},
  modulelabel/.style={font=\scriptsize,inner sep=0.8pt,text=ModRed},
  smalllabel/.style={font=\scriptsize,inner sep=1pt,text=DarkGray}
}

\usetikzlibrary{decorations.markings}

\tikzset{
  midarrow/.style={
    postaction={
      decorate,
      decoration={
        markings,
        mark=at position 0.65 with {\arrow{>}}
      }
    }
  }
}

\newcommand{\HKet}[1]{%
  \left|\HState{#1}\right\rangle
}

\newcommand{\VKet}[1]{%
  \left|\VState{#1}\right\rangle
}

\newcommand{\IDiagram}[1][0.5]{%
\vcenter{\hbox{%
\begin{tikzpicture}[scale=0.6,baseline={(0,0)}]

    \draw[black,line width=1pt,line cap=round]
      (-0.40,-1.00)--(-0.40,1.00);

    \draw[black,line width=1pt,line cap=round]
      ( 0.40,-1.00)--( 0.40,1.00);

    \node[black,left=5pt]  at (-0.4,0) {$a$};
    \node[black,right=5pt] at ( 0.4,0) {$b$};

    \node[black,above=2pt] at (0,0.70) {$l$};
    \node[black,below=2pt] at (0,-0.70) {$h$};

\end{tikzpicture}}}%
}

\newcommand{\EDiagram}[1][0.6]{%
\vcenter{\hbox{%
\begin{tikzpicture}[scale=0.6,baseline={(0,0)}]

    \draw[
      black,
      line width=1pt,
      line cap=round
    ]
      (-0.60,0.95)
      .. controls (-0.55,0.35) and (-0.32,0.18) ..
      (0,0.18)
      .. controls (0.32,0.18) and (0.55,0.35) ..
      (0.60,0.95);

    \draw[
      black,
      line width=1pt,
      line cap=round
    ]
      (-0.60,-0.95)
      .. controls (-0.55,-0.35) and (-0.32,-0.18) ..
      (0,-0.18)
      .. controls (0.32,-0.18) and (0.55,-0.35) ..
      (0.60,-0.95);

    \node[black,left=5pt]  at (-0.50,0) {$a$};
    \node[black,right=5pt] at ( 0.50,0) {$b$};

    \node[black,above=4pt] at (0,0.50) {$l$};
    \node[black,below=4pt] at (0,-0.50) {$h$};

\end{tikzpicture}}}%
}

\newcommand{\sixj}[6]{%
\left[
\begin{matrix}
#1 & #2 & #3\\
#4 & #5 & #6
\end{matrix}
\right]
}

\newcommand{\HState}[2][0.72]{%
  \vcenter{\hbox{%
  \begin{tikzpicture}[scale=#1,baseline={(0,0)}]

    \def\halfblue{0.3}
    \def\redleg{0.4}

    \coordinate (L) at (-\halfblue,0);
    \coordinate (R) at ( \halfblue,0);

    \draw[algebra]
      (L)--(R);

    \node[channel,above=2pt,scale=1.0]
      at (0,0)
      {$#2$};

    \draw[module] (L)--++(150:\redleg);
    \draw[module] (L)--++(210:\redleg);

    \draw[module] (R)--++(30:\redleg);
    \draw[module] (R)--++(-30:\redleg);

  \end{tikzpicture}}}%
}

\newcommand{\VState}[2][0.72]{%
  \vcenter{\hbox{%
  \begin{tikzpicture}[scale=#1,baseline={(0,0)}]

    \def\halfblue{0.3}
    \def\redleg{0.4}

    \coordinate (T) at (0, \halfblue);
    \coordinate (B) at (0,-\halfblue);

    \draw[algebra]
      (B)--(T);

    \node[channel,right=2pt,scale=1.0]
      at (0,0)
      {$#2$};

    \draw[module] (T)--++(60:\redleg);
    \draw[module] (T)--++(120:\redleg);

    \draw[module] (B)--++(240:\redleg);
    \draw[module] (B)--++(300:\redleg);

  \end{tikzpicture}}}%
}

\newcommand{\AModuleBlock}[3][0.62]{%
\vcenter{\hbox{%
\begin{tikzpicture}[scale=#1,baseline={(0,0)}]
  \coordinate (T) at (0,0.46);
  \coordinate (B) at (0,-0.46);

  \draw[algebra] (B) -- (T);

  \draw[module] (T) -- ++(135:0.52);
  \draw[module] (T) -- ++(45:0.52);
  \draw[module] (B) -- ++(225:0.52);
  \draw[module] (B) -- ++(315:0.52);

  \node[channel, right=2pt] at (0,0.08) {$#2$};
  \node[modulelabel, right=2pt] at (0.16,-0.60) {$#3$};
\end{tikzpicture}}}%
}

\newcommand{\A}{\mathcal A}

\newif\ifappendixtoc

\let\OriginalAddToContents\addtocontents
\renewcommand{\addtocontents}[2]{%
  \def\TargetContentsFile{#1}%
  \def\MainContentsFile{toc}%
  \ifx\TargetContentsFile\MainContentsFile
    \ifappendixtoc
      \OriginalAddToContents{#1}{#2}%
    \fi
  \else
    \OriginalAddToContents{#1}{#2}%
  \fi
}

\begin{document}

\title{Triangular lattice critical points from categorical data}

\author{Rui Peng}
\affiliation{School of Physics, Peking University, Beijing 100871, China}

\author{Zhijun Yin}
\affiliation{School of Physics, Peking University, Beijing 100871, China}

\author{Ling-Yan Hung}
\email[]{lyhung@tsinghua.edu.cn}
\affiliation{Yau Mathematical Sciences Center, Tsinghua University, Beijing 100084, China}
\affiliation{Beijing Institute of Mathematical Sciences and Applications, Beijing 101408, China}

\author{Anran Jin}
\email[]{jinar@mail.tsinghua.edu.cn}
\affiliation{Yau Mathematical Sciences Center, Tsinghua University, Beijing 100084, China}

\author{Kaixin Ji}
\email[]{kaixinji@cuhk.edu.hk }
\affiliation{Department of Physics, The Chinese University of Hong Kong, Shatin, New Territories, Hong Kong, China}
\affiliation{Department of Physics,  Fudan University, Shanghai 200433, China}

\begin{abstract}
We revisit the problem of competing anyon condensation at the boundary of a \((2+1)\)-dimensional Levin–Wen path integral to predict phase transitions in two-dimensional lattice models. We generalize the equal-weight condition on the square lattice in \cite{2D_CFT_Factory} to an equal-distance criterion: the local boundary tensor has equal categorical overlaps with the normalized states of the competing condensates. On the triangular and honeycomb lattices, this criterion recovers the exact ferromagnetic transition manifolds of the Potts model and its \(A_{k+1}\) restricted solid-on-solid realizations. Moreover, applied pairwise to three competing condensates, it provides closed-form analytical predictions for the two non-integrable Ising critical lines in the Ashkin-Teller phase diagram. Local \(F\)-moves implement the Kramers–Wannier duality between the triangular and honeycomb lattices. On the kagome lattice, the same criterion yields Wu’s approximate critical polynomial for the Potts model, and also  predictions for all three ferromagnetic phase boundaries of the symmetric kagome Ashkin–Teller model. 
We extend symmetry-preserving tensor-network renormalization to these geometries and find close agreement with the predicted boundaries away from a small region where the Ashkin–Teller branches meet.
\end{abstract}
\maketitle
\section{Introduction}
Locating critical points and phase boundaries in two-dimensional (2D) statistical models and their associated quantum systems is an important problem in the study of strongly correlated many-body physics. Traditionally, analytical determination of criticality relies on exact integrability and Kramers--Wannier (KW) self-duality \cite{Baxter1982Exactly, Dual-relation-wu}, which are absent in more complicated lattices and generic models. Beyond square lattice, such as triangular, honeycomb, and kagome lattices, standard self-duality is obscured because these lattices are not self-dual, and adding multi-spin interactions or frustrations generically breaks integrability. Consequently, iconic problems such as the critical manifold of the kagome-lattice $Q$-state Potts (or restricted solid-on-solid, RSOS) model \cite{F_Y_Wu_1979, Wu_2010_kagome_1, Jacobsen_2012_Pott_RSOS_kagome} and the full phase diagram of the Ashkin--Teller (AT) model on triangular and kagome lattices \cite{AT-critical-exact-1979, Lv_2011_AT, Huang2013hintermann} have long lacked a unified analytical framework where integrability is broken. %

Recent advances in topological holography (or symmetry topological order, SymTO) offer a new perspective on 2D criticality prediction\cite{2D_CFT_Factory, Jin_2026}. Topological holographic principle asserts that a $(1+1)$D theory with categorical symmetry described by a unitary fusion category (UFC) $\mathcal{F}$ is realized as a $(2+1)$D topological path-integral $Z(\mathcal{F})$ over a sandwich with appropriate boundary conditions. This relation is realized in the strange correlator $Z_{\mathrm{SC}} = \langle \Omega | \Psi(\mathcal{F}) \rangle_{\mathrm{SN}}$ \cite{Vanhove2018Mapping,Chen2024CFTD,2D_CFT_Factory}, where $\ket{\Psi(\mathcal{F})}$ is the 2D string-net ground state with input UFC $\mathcal{F}$~\cite{Levin2005stringnet} prepared by a 3D path-integral over a sandwich, and $\bra{\Omega}$ is an appropriately chosen state on the 2D surface that selects the boundary condition. Explicitly, 2D gapped phases are shown to correspond to boundary conditions $\langle \Omega |$ constructed from a single Frobenius algebra $\A \in \mathcal{F}$ (characterizing anyon condensation), whereas critical theories emerge from the interpolation among multiple anyon condensates each characterized by a different Frobenius algebra. An equal-weight superposition of normalized Frobenius algebra states in a local unit cell surrounded by shared module $M$ of the competing algebra, $\langle \omega_{\mathrm{critical}} | = \langle \hat{\A}_0 | + \langle \hat{\A}_1 |$, was shown to recover 2D critical models on the square lattice \cite{2D_CFT_Factory}.

The square lattice is special as a self-dual lattice with equal numbers of vertices and plaquettes, which justifies the equal weight condition that treats electric/magnetic condensates democratically. If competing anyon condensation is a universal principle, a crucial and natural step would be to generalize this construction to include more general lattices.

In this Letter, we substantially extend the success for square lattice \cite{2D_CFT_Factory}, and establish a generalized equal-weight algebraic competition that covers triangular, honeycomb, and kagome lattices. We show that the "equal-weight" principle suitable for square lattice should be generalized to the {\bf "equal-distance" principle}. i.e. 
\begin{equation}
    \langle  \omega| \hat{\A}_1 \rangle = \langle  \omega| \hat{\A}_2 \rangle = \cdots = \langle  \omega| \hat{\A}_n \rangle.
\end{equation}
Here the inner-product is again constructed based on the trace of the tensor category. The equal-distance equation reduces to the equal-weight condition \cite{2D_CFT_Factory} for square lattice, but they are generically different. This paper illustrates that the former is key to generalizing to more general lattices. In this paper, for the class of lattices we explored, we will focus on a local $C_3$-symmetric unit cell. The equal-distance principle yields a universal algebraic prediction for criticality that depends solely on the categorical data from the input unitary fusion category. Remarkably, this purely categorical principle not only unifies known exact results without invoking the star--triangle relation, but also produces highly accurate analytical predictions for non-integrable critical manifolds:

(i) \textit{Integrable models on triangular and honeycomb lattices.}---Taking either $\text{Vec}_{Z_Q}$ or $A_{k+1}$  categories as the fusion category, the equal-distance principle exactly reproduces the critical manifold in $Q$-state Potts and $A_{k+1}$ RSOS models with anisotropic pair and three-body couplings~\cite{F_Y_Wu_1979,Maillard1993exact} on triangular/honeycomb lattice. Through local $F$ moves, or what we called the generalized Kramers-Wannier (KW) duality, we can relate the triangular couplings to the honeycomb couplings. On $Q$-state Potts and $A_{k+1}$ RSOS models, this duality is exactly the triangular-honeycomb Potts duality relation~\cite{Burkhardt1978Exact} and its RSOS extension~\cite{Richard_2005_RSOS_Potts}.

(ii) \textit{Categorical derivation of Wu's conjecture on kagome  lattice.}---To address the kagome lattice, where upward and downward dual triangles share edges, we introduce a module-bubble insertion to each algebra edge. Strikingly, our equal-distance condition analytically derives Wu's famous sextic critical equation for the kagome Potts/RSOS model \cite{F_Y_Wu_1979, Wu_2010_kagome_1}, revealing that its exceptional accuracy stems from local algebraic balance in the underlying SymTFT.

(iii) \textit{Analytical prediction of phase diagrams for non-integrable Ashkin--Teller models.}---Applied to the three competing algebras $\A_0 \subset \A_1 \subset \A_2$ in the $A_5$ category, we reproduce the AT model on triangular, honeycomb and kagome lattices. On the triangular and honeycomb lattice, our framework recovers the exact self-dual critical line \cite{AT-critical-exact-1979} and provides closed-form analytical expressions for the remaining two non-integrable Ising critical lines. Extending the module-bubble construction to the kagome AT model, we derive, for the first time, closed-form analytical expressions for all three critical branches in the $(J,K)$ phase diagram. 

Finally, we implement a categorical symmetric tensor-network renormalization group (RG) algorithm tailored to these geometries, demonstrating that our analytical equal-distance predictions align with the numerical phase boundaries with remarkable precision.

\section{Anyon competitions on triangular-type lattices}

\begin{figure}[htbp]
\centering
\begin{tikzpicture}[scale=0.58]

\def\redside{0.48}

\def\blen{0.75}

\pgfmathsetmacro{\Rtri}{\redside/sqrt(3)}

\pgfmathsetmacro{\D}{\blen + 2*\Rtri}

\pgfmathsetmacro{\hx}{sqrt(3)*\D/2}
\pgfmathsetmacro{\hy}{\D/2}

\pgfmathsetmacro{\stub}{\Rtri + \blen}

\newcommand{\V}[2]{({#1*\hx},{#2*\hy})}

\foreach \xa/\ya/\xb/\yb in {
  -3/-1/-3/1,
  -3/-1/-2/-2,
  -3/1/-2/2,
  -2/-4/-2/-2,
  -2/-4/-1/-5,
  -2/-2/-1/-1,
  -2/2/-2/4,
  -2/2/-1/1,
  -2/4/-1/5,
  -1/-5/0/-4,
  -1/-1/-1/1,
  -1/-1/0/-2,
  -1/1/0/2,
  -1/5/0/4,
  0/-4/0/-2,
  0/-4/1/-5,
  0/-2/1/-1,
  0/2/0/4,
  0/2/1/1,
  0/4/1/5,
  1/-5/2/-4,
  1/-1/1/1,
  1/-1/2/-2,
  1/1/2/2,
  1/5/2/4,
  2/-4/2/-2,
  2/-2/3/-1,
  2/2/2/4,
  2/2/3/1,
  3/-1/3/1
}
{
  \draw[algebra]
    \V{\xa}{\ya}
    --
    \V{\xb}{\yb};
}

\draw[algebra]
  \V{-1}{5} -- ++(90:\stub);

\draw[algebra]
  \V{1}{5} -- ++(90:\stub);

\draw[algebra]
  \V{-2}{4} -- ++(150:\stub);

\draw[algebra]
  \V{2}{4} -- ++(30:\stub);

\draw[algebra]
  \V{-3}{1} -- ++(150:\stub);

\draw[algebra]
  \V{3}{1} -- ++(30:\stub);

\draw[algebra]
  \V{-3}{-1} -- ++(210:\stub);

\draw[algebra]
  \V{3}{-1} -- ++(330:\stub);

\draw[algebra]
  \V{-2}{-4} -- ++(210:\stub);

\draw[algebra]
  \V{2}{-4} -- ++(330:\stub);

\draw[algebra]
  \V{-1}{-5} -- ++(270:\stub);

\draw[algebra]
  \V{1}{-5} -- ++(270:\stub);

\newcommand{\UpTriangle}[2]{%
  \pgfmathsetmacro{\tx}{#1*\hx}%
  \pgfmathsetmacro{\ty}{#2*\hy}%
  \begin{scope}[shift={(\tx,\ty)}]
    \draw[
      module,
      fill=white
    ]
      (90:\Rtri)
      --
      (210:\Rtri)
      --
      (330:\Rtri)
      -- cycle;
  \end{scope}%
}

\newcommand{\DownTriangle}[2]{%
  \pgfmathsetmacro{\tx}{#1*\hx}%
  \pgfmathsetmacro{\ty}{#2*\hy}%
  \begin{scope}[shift={(\tx,\ty)}]
    \draw[
      module,
      fill=white
    ]
      (30:\Rtri)
      --
      (150:\Rtri)
      --
      (270:\Rtri)
      -- cycle;
  \end{scope}%
}

\UpTriangle{-1}{5}
\UpTriangle{1}{5}

\UpTriangle{-2}{2}
\UpTriangle{0}{2}
\UpTriangle{2}{2}

\UpTriangle{-3}{-1}
\UpTriangle{-1}{-1}
\UpTriangle{1}{-1}
\UpTriangle{3}{-1}

\UpTriangle{-2}{-4}
\UpTriangle{0}{-4}
\UpTriangle{2}{-4}

\DownTriangle{-2}{4}
\DownTriangle{0}{4}
\DownTriangle{2}{4}

\DownTriangle{-3}{1}
\DownTriangle{-1}{1}
\DownTriangle{1}{1}
\DownTriangle{3}{1}

\DownTriangle{-2}{-2}
\DownTriangle{0}{-2}
\DownTriangle{2}{-2}

\DownTriangle{-1}{-5}
\DownTriangle{1}{-5}

\draw[black!80, line width=0.65pt, dash pattern=on 2.5pt off 1.7pt]
  \V{0}{2} circle[radius=1.28];
\end{tikzpicture}

\caption{The triangle-honeycomb lattice for 2D tensor network states. The blue edges are placed with Frobenius algebra objects and their superpositions. The red edges are placed with the common module of the Frobenius algebras on the blue edges. The unit cell on which the equal-distance condition resides is encircled by the dashed line.}
\label{fig:triangle-honey}

\end{figure}
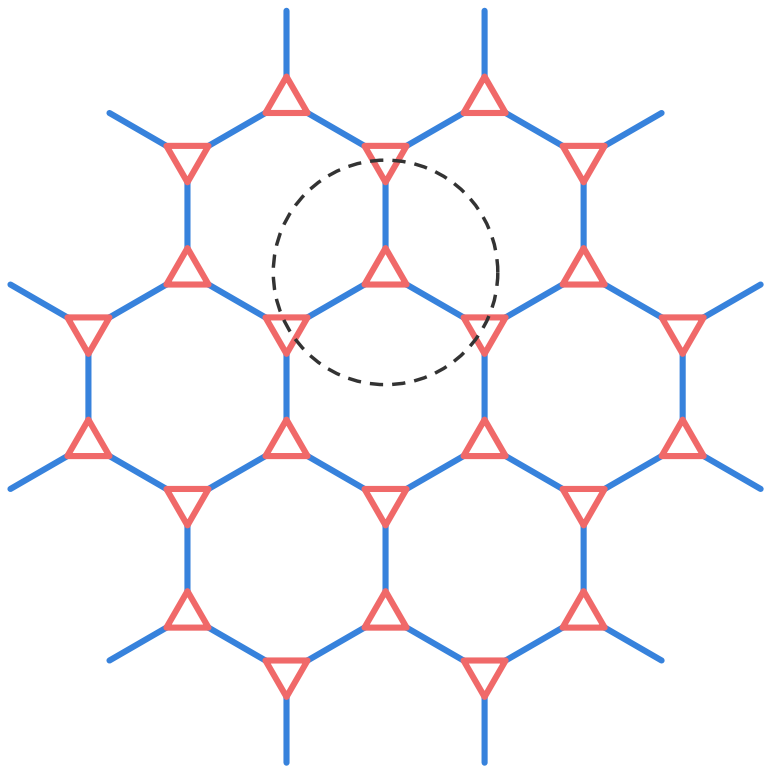

We present a simple anyon equal-distance competition condition on the unit cells of the triangle-honeycomb lattice in Fig.~\ref{fig:triangle-honey}. Later, we will show that the critical points of a wide range of statistical models on various triangular-type lattices, including triangular, honeycomb and kagome lattices, can be identified by this simple local condition.

Specifically, consider the subgraph which will be the analogue of a unit cell in the classes of lattices we consider:
\begin{equation}
    \ket{\A_i}  \coloneqq \left|  \vcenter{\hbox{%
  \begin{tikzpicture}[scale=0.56,baseline={(0,-0.02)}]
    \coordinate (c1) at (90:0.62);
    \coordinate (c2) at (210:0.62);
    \coordinate (c3) at (330:0.62);
    \coordinate (o1) at (90:1.58);
    \coordinate (o2) at (210:1.58);
    \coordinate (o3) at (330:1.58);
    \draw[module] (c1)--(c2)--(c3)--cycle;
    \draw[algebra] (c1)--(o1) node[channel,pos=0.50,right=1.5pt] {$\mathcal{A}_i$};
    \draw[algebra] (c2)--(o2) node[channel,pos=0.50,above left=-1pt] {$\A_i$};
    \draw[algebra] (c3)--(o3) node[channel,pos=0.50,above right=-1pt] {$\A_i$};
    \draw[module] (o1)--++(60:0.56);
    \draw[module] (o1)--++(120:0.56);
    \draw[module] (o2)--++(180:0.56);
    \draw[module] (o2)--++(240:0.56);
    \draw[module] (o3)--++(0:0.56);
    \draw[module] (o3)--++(-60:0.56);
  \end{tikzpicture}}}\right\rangle, \qquad \ket{\hat{\A}_i}  = \frac{1}{N_{\A_i,M}} \ket{\A_i},
\end{equation}
where the red edges are placed with the common module $M$ of the set of Frobenius algebras $\{\A_i\}_i$. This fusion diagram represents the local tensor block of the gapped boundary condensing the Frobenius algebra $\A_i$. Evaluating the categorical trace yields the normalization factor $N_{\A_i,M} = \sqrt{\langle \A_i | \A_i \rangle} = d_M^{5/2} d_{\A_i}$, where $d_{\A_i}$ and $d_M$ are the quantum dimensions of $\A_i$ and $M$. The calculation details of the categorical trace can be found in Appendix~\ref{app:equal-distance}. 

On the other hand, the competing condensate has a local tensor block on each unit cell as:

\begin{equation}
\begin{aligned}
&\bra{\omega^\phi(\mathbf{r_1,r_2,r_3})} = \left\langle  \vcenter{\hbox{%
  \begin{tikzpicture}[scale=0.56,baseline={(0,-0.02)}]
    \coordinate (c1) at (90:0.62);
    \coordinate (c2) at (210:0.62);
    \coordinate (c3) at (330:0.62);
    \coordinate (o1) at (90:1.58);
    \coordinate (o2) at (210:1.58);
    \coordinate (o3) at (330:1.58);
    \draw[module] (c1)--(c2)--(c3)--cycle;
    \node[text=black,font=\scriptsize,inner sep=0pt]
      at (0,0.1) {$\phi$};
    \draw[algebra] (c1)--(o1) node[channel,pos=0.50,right=1.5pt] {$\sum_i r_1^i \A_i$};
    \draw[algebra] (c2)--(o2) node[channel,pos=0.50,above left=-1pt] {$\sum_j r_2^j \A_j$};
    \draw[algebra] (c3)--(o3) node[channel,pos=0.50,above right=-1pt] {$\sum_k r_3^k \A_k$};
    \draw[module] (o1)--++(60:0.56);
    \draw[module] (o1)--++(120:0.56);
    \draw[module] (o2)--++(180:0.56);
    \draw[module] (o2)--++(240:0.56);
    \draw[module] (o3)--++(0:0.56);
    \draw[module] (o3)--++(-60:0.56);
  \end{tikzpicture}}} \right|\\ &= \sum_{i,j,k} r^i_1 r^j_2 r^k_3 \phi_{ijk} \left\langle  \vcenter{\hbox{%
  \begin{tikzpicture}[scale=0.56,baseline={(0,-0.02)}]
    \coordinate (c1) at (90:0.62);
    \coordinate (c2) at (210:0.62);
    \coordinate (c3) at (330:0.62);
    \coordinate (o1) at (90:1.58);
    \coordinate (o2) at (210:1.58);
    \coordinate (o3) at (330:1.58);
    \draw[module] (c1)--(c2)--(c3)--cycle;
    \draw[algebra] (c1)--(o1) node[channel,pos=0.50,right=1.5pt] {$\A_i$};
    \draw[algebra] (c2)--(o2) node[channel,pos=0.50,above left=-1pt] {$\A_j$};
    \draw[algebra] (c3)--(o3) node[channel,pos=0.50,above right=-1pt] {$\A_k$};
    \draw[module] (o1)--++(60:0.56);
    \draw[module] (o1)--++(120:0.56);
    \draw[module] (o2)--++(180:0.56);
    \draw[module] (o2)--++(240:0.56);
    \draw[module] (o3)--++(0:0.56);
    \draw[module] (o3)--++(-60:0.56);
  \end{tikzpicture}}}\right|,
  \end{aligned}
  \label{eq:equal distance}
\end{equation}
where we have allowed anisotropic coupling by placing different weights of superposition $\{\mathbf{r_1,r_2,r_3}\}$ of Frobenius algebras on the three blue edges. Notice that the superscripts $i,j,k$ are indices of the weight parameters instead of powers. We have also added a three-body interaction term $\phi_{ijk}$ to the superposition. These modifications extend the ansatz on square unit cells proposed in Ref.~\cite{2D_CFT_Factory}.

The anyon equal-distance competition condition then states that a critical (1+1)D system carrying categorical symmetry $\mathcal{F}$ on the triangle-honeycomb lattice can be formed by the strange correlator $Z = \bra{\Omega^\phi(\mathbf{r})}\Psi(\mathcal{F})\rangle_\mathrm{SN}$ when 
\begin{equation}
    \langle \omega^\phi(\mathbf{r}) | \hat{\A}_0\rangle = \langle \omega^\phi(\mathbf{r}) | \hat{\A}_1\rangle = \cdots = \langle \omega^\phi(\mathbf{r}) | \hat{\A}_{n-1}\rangle,
    \label{eq:universal_equal_weight}
\end{equation}
where the anisotropic weights are collected into a single array $\mathbf{r}$. Notice that Eq.~\eqref{eq:universal_equal_weight} is a condition on the weight parameters $\mathbf{r}$. In the following sections, we will show that by choosing appropriate UFCs, competing Frobenius algebras and three-body interactions, we recover various (1+1)D statistical models on triangular-type lattices by mapping their model parameters to the anyon competition weight. Eq.~\eqref{eq:universal_equal_weight} then determines the critical couplings of the corresponding statistical models, reproducing known results and producing new analytical predictions.

\section{Examples on regular triangular lattice}
\label{sec:triangular examples}
{\it The Fortuin--Kasteleyn representation on triangular lattice.}\,\,As a first benchmark, consider the triangular-lattice $Q$-state Potts model with anisotropic pair and three-body interactions. The partition function is the product of local weights on each triangle connecting three nearest neighbour spins. The local weight is given by: 
\begin{equation}
W_\Delta(\sigma_1,\sigma_2,\sigma_3) = A + B_1\delta_{\sigma_1,\sigma_2}+B_2\delta_{\sigma_2,\sigma_3}+B_3\delta_{\sigma_3,\sigma_1} + C\delta_{\sigma_1,\sigma_2}\delta_{\sigma_2,\sigma_3},\label{eq:generic-potts-partition-func}
\end{equation}
where $\sigma_i \in \{0,1,\cdots,Q-1\}$ are the degree of freedom on the triangular vertices. This family of statistical models can be mapped to the strange correlators with $\text{Vec}_{Z_Q}$ as input category. The simple objects of $\text{Vec}_{Z_Q}$ are $\{0,1,\cdots,Q-1\}$, with fusion rules given by the modulo-$Q$ addition. The surface graph is shown in Fig.~\ref{fig:triangle-honey}. The competing Frobenius algebras are $\A_0 = 0$ and $\A_1 = \bigoplus_{g=0}^{Q-1}g$ with common module $M = \bigoplus_{g=0}^{Q-1}g$. Choose $\phi_{000} = 1$.  One can show that the standard parameterizations in Eq.~\eqref{eq:generic-potts-partition-func} can be expressed as (See Appendix~\ref{App:triangular-potts-mapping} for a detailed derivation of the mapping of the models.) 
\begin{equation}
\begin{split}
&A = \phi_{111}r_1r_2r_3\\
&B_1 = \phi_{110}r_1r_2, B_2 = \phi_{011}r_2r_3, B_3 = \phi_{101}r_1r_3\\
&C = 1 + \phi_{100}r_1 + \phi_{010}r_2 + \phi_{001}r_3, 
\label{eq:potts mapping}
\end{split}    
\end{equation}
which corresponds to interpolation of anyon condensates in $\text{Vec}_{Z_Q}$. 
The equal-distance condition Eq.~\eqref{eq:universal_equal_weight} then predicts the phase-transition points at 
\begin{equation}
Q\phi_{111}r_1r_2r_3 = 1 + \phi_{100}r_1 + \phi_{010}r_2 + \phi_{001}r_3.
\label{eq:FK anyon}
\end{equation}
Under the above identification, Eq.~\eqref{eq:FK anyon} translates precisely to
\begin{equation}
QA = C,    
\end{equation}
reproducing the well-known ferromagnetic transition manifold of the
triangular-lattice Potts model in its Fortuin--Kasteleyn (FK)
representation~\cite{Maillard1993exact,Wu_2010_kagome_1}. 
Notice that $Q = d_{\A_1}/d_{\A_0}$ is the ratio between the quantum dimensions of the competing Frobenius algebras. 

The FK models adopt the RSOS height representation at $Q=4\cos^2[\pi/(k+2)]$, with integer $k\geq2$~\cite{Richard_2005_RSOS_Potts,Jacobsen_2017_RSOS}. These models are realized as strange correlators with input category $A_{k+1}$ fusion category. The simple objects of $A_{k+1}$ are labeled $0,1,\cdots,k$ and their fusion rules are
\begin{equation}
a \otimes b = |a-b|\oplus(|a-b|+2)\oplus \cdots \oplus \min\{a+b,2k-a-b\}.    
\end{equation}
Through competing Frobenius algebras $\mathcal{A}_0=0$ and $\A_1=0\oplus2$ with common module $M=1$, Eq.~\eqref{eq:universal_equal_weight} again reduces to $QA = C$, where the relation $Q = d_{\A_1}/d_{\A_0}$ still holds, for all $k$. A detailed model mapping for the RSOS model is placed in Appendix~\ref{app:triangular-rsos-mapping}.
\\
\\
\textit{Analytical phase diagram of triangular Ashkin-Teller model}
\,\,The symmetric triangular-lattice Ashkin–Teller (AT) model consists of two Ising variables, $\sigma_i,\tau_i = \pm1$, on each vertex, with local weight
\begin{equation}
W_\Delta = \exp\left[\sum_{<ij>\subset\Delta}J(\sigma_i\sigma_j + \tau_i\tau_j)+K\sigma_i\sigma_j\tau_i\tau_j\right],  \label{eq:at-hamiltonian-tri} 
\end{equation}
where the sum runs over the three edges of a triangle. The full analytical phase diagram of the AT model on triangular lattice is a long open problem. Here we present the equal-distance condition making predictions of the phase boundaries which are closely matched by numerical checks up to a small region near the tri-critical point. 

We compete three Frobenius algebras $\A_0 = 0$, $\A_1 = 0\oplus4$ and $\A_2 = 0\oplus2\oplus4$, with common module $M = 2$ in $A_5$. For an isotropic parametrization of each algebra edge as $\ket{0} + y\ket{2} + z\ket{4}$, comparison of the local weights gives the model mapping:
\begin{equation}
    J = \frac{1}{4} \ln \frac{1}{z}, \quad K = -\frac{1}{2} \ln \frac{y}{\sqrt{2z}}.\label{eq:match-triangular-AT}
\end{equation}
Solving the equal-distance condition between each pair of Frobenius algebras gives the following three analytical phase boundaries:
\begin{equation}
\begin{split}
&\A_0 \text{--} \A_2: \qquad e^{-4K}=\frac{1}{2}(e^{4J}-1),\\
    &\A_0 \text{--} \A_1:\qquad 
    J = \frac{1}{8}\ln 3,\\
    &\A_1 \text{--} \A_2:\qquad
    K = \frac{1}{4}
    \ln\left[
    \frac{6(e^{4J}+1)}{e^{8J}+3}
    \right].
\end{split}
    \label{Eq:triangleATphase}
\end{equation}
The first relation recovers the known self-dual line \cite{AT-critical-exact-1979}, while the other two
are analytical predictions from the equal-distance ansatz. To verify the prediction, we check Eq.~\eqref{Eq:triangleATphase} against RG numerics in Fig.~\ref{fig:at-tri}. The detailed RG algorithm generating numerical phase diagrams can be found in Appendix~\ref{app:tensor-rg}. It can be seen that the three analytical phase boundary lines match with the numerical results closely except for a small deviation around the tri-critical point.

\begin{figure*}[t]
\centering

\includegraphics[width=0.8\textwidth]{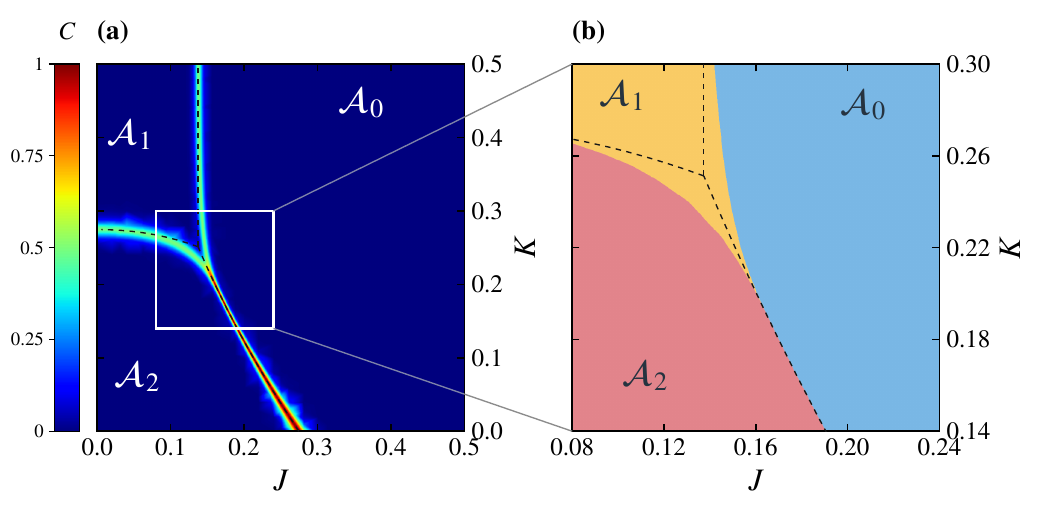}
\caption{Numerical phase diagram of the triangular-lattice Ashkin--Teller model in the $(J, K)$ parameter space compared with analytical predictions. (a) Color map of the effective central charge $C_{\mathrm{eff}}$ evaluated at the fifth RG step. The white solid rectangle outlines the zoomed-in window displayed in (b). (b) Phase regions $\mathcal{A}_0$, $\mathcal{A}_1$, and $\mathcal{A}_2$ identified by the fixed-point algebra to which the RG tensor flows. In both panels, the dashed curves denote the analytical equal-distance predictions \eqref{Eq:triangleATphase}. 
}
\label{fig:at-tri}
\end{figure*}

\section{Honeycomb lattice: generalized Kramers-Wannier Duality}
The phase transition points of the same set of statistical models on the honeycomb lattice can well be calculated by the anyon equal-distance condition. In fact, they can be realized on the honeycomb-triangle lattice shown in Fig.~\ref{fig:honeycomb-triangle lattice}, where a similar equal-distance condition on the smallest unit cell can be defined. On the other hand, through F-moves, the honeycomb-triangle unit cell can be transformed to the triangle-honeycomb unit cell. Hence, we can relate the competition parameters on the honeycomb lattice to those on the triangular lattice, and thus their equal-distance points. This transformation generalizes the Kramers-Wannier (KW) duality relating triangle and honeycomb lattice~\cite{Kim1974Exact,Burkhardt1978Exact,Wu1976Duality}.

\par\medskip
\noindent
\begin{minipage}{\linewidth}
\captionsetup{type=figure}
\centering

\begin{subfigure}{\linewidth}
\centering
\begin{tikzpicture}[scale=0.865,line cap=round,line join=round]
  \def\redside{0.58}
  \def\blen{0.47}
  \pgfmathsetmacro{\D}{2*\redside+\blen}
  \pgfmathsetmacro{\H}{sqrt(3)*\D/2}

  \foreach \name/\xx/\yy in {
      A/{-\D/2}/{\H}, B/{\D/2}/{\H},
      C/{-\D}/0, D/0/0, E/{\D}/0,
      F/{-\D/2}/{-\H}, G/{\D/2}/{-\H}
  }{%
    \coordinate (\name c) at (\xx,\yy);
    \foreach \i in {0,...,5}{%
      \coordinate (\name\i) at
        ($(\name c)+(60*\i:\redside)$);
    }
    \draw[module]
      (\name0)--(\name1)--(\name2)--
      (\name3)--(\name4)--(\name5)--cycle;
  }

  \foreach \a/\b in {A0/B3,A4/C1,A5/D2,B4/D1,B5/E2,C0/D3,D0/E3,C5/F2,D4/F1,D5/G2,E4/G1,F0/G3}{%
    \draw[algebra] (\a)--(\b);
  }

  \foreach \p/\theta in {A1/60,A2/120,A3/180,B0/0,B1/60,B2/120,C2/120,C3/180,C4/240,E0/0,E1/60,E5/300,F3/180,F4/240,F5/300,G0/0,G4/240,G5/300}{%
    \draw[algebra] (\p)--++(\theta:\blen);
  }
\end{tikzpicture}
\caption{Lattice geometry.}
\label{fig:honeycomb-triangle lattice}
\end{subfigure}%
\par\smallskip
\begin{subfigure}{\linewidth}
\centering
\resizebox{0.69\linewidth}{!}{%
\begin{tikzpicture}[
  line cap=round,
  line join=round,
  f move outline/.style={
    black!80,
    line width=0.65pt,
    dash pattern=on 2.5pt off 1.55pt
  }
]

  \def\redlen{0.50}
  \def\blen{0.46}
  \def\extred{0.30}
  \pgfmathsetmacro{\Rtri}{\redlen/sqrt(3)}
  \def\Rhex{0.635}
  \pgfmathsetmacro{\triYCenter}{(\Rtri+\blen)/4}

  \begin{scope}[shift={(-1.94,0)}]
    \coordinate (H1) at
      ({-\Rhex/2},{ sqrt(3)*\Rhex/2});
    \coordinate (H2) at
      ({ \Rhex/2},{ sqrt(3)*\Rhex/2});
    \coordinate (H3) at (\Rhex,0);
    \coordinate (H4) at
      ({ \Rhex/2},{-sqrt(3)*\Rhex/2});
    \coordinate (H5) at
      ({-\Rhex/2},{-sqrt(3)*\Rhex/2});
    \coordinate (H6) at (-\Rhex,0);

    \draw[algebra] (H1)--(H2);
    \draw[module]  (H2)--(H3);
    \draw[algebra] (H3)--(H4);
    \draw[module]  (H4)--(H5);
    \draw[algebra] (H5)--(H6);
    \draw[module]  (H6)--(H1);

    \draw[module] (H1)--++(120:\extred);
    \draw[module] (H2)--++(60:\extred);
    \draw[module] (H3)--++(0:\extred);
    \draw[module] (H4)--++(300:\extred);
    \draw[module] (H5)--++(240:\extred);
    \draw[module] (H6)--++(180:\extred);

    \foreach \p/\q/\angle in {H1/H2/0,H3/H4/60,H5/H6/120}{%
      \coordinate (Fcenter) at ($(\p)!0.5!(\q)$);
      \draw[
        f move outline,
        rotate around={\angle:(Fcenter)}
      ] (Fcenter) ellipse[x radius=0.46,y radius=0.24];
    }
  \end{scope}

  \draw[->,black,line width=1.05pt]
    (-0.82,0)--(0.82,0)
    node[midway,above=2pt,font=\footnotesize]
    {$F$-move};

  \begin{scope}[shift={(1.94,-\triYCenter)}]
    \coordinate (Lt) at (0,\Rtri);
    \coordinate (Ll) at
      ({-\Rtri*cos(30)},{-\Rtri*sin(30)});
    \coordinate (Lr) at
      ({ \Rtri*cos(30)},{-\Rtri*sin(30)});

    \draw[module] (Lt)--(Ll)--(Lr)--cycle;

    \coordinate (Ltop) at (0,{\Rtri+\blen});
    \coordinate (Lbl) at
      ({-\Rtri*cos(30)-\blen*cos(30)},
       {-\Rtri*sin(30)-\blen*sin(30)});
    \coordinate (Lbr) at
      ({ \Rtri*cos(30)+\blen*cos(30)},
       {-\Rtri*sin(30)-\blen*sin(30)});

    \draw[algebra] (Lt)--(Ltop);

    \draw[algebra] (Ll)--(Lbl);

    \draw[algebra] (Lr)--(Lbr);

    \draw[module]
      (Ltop)--++(60:\extred)
      (Ltop)--++(120:\extred);
    \draw[module]
      (Lbl)--++(180:\extred)
      (Lbl)--++(240:\extred);
    \draw[module]
      (Lbr)--++(0:\extred)
      (Lbr)--++(300:\extred);

    \foreach \p/\q/\angle in {Lt/Ltop/90,Ll/Lbl/210,Lr/Lbr/330}{%
      \coordinate (Fcenter) at ($(\p)!0.5!(\q)$);
      \draw[
        f move outline,
        rotate around={\angle:(Fcenter)}
      ] (Fcenter) ellipse[x radius=0.345,y radius=0.20];
    }
  \end{scope}

\end{tikzpicture}%
}
\caption{Local $F$-move.}
\label{fig:triangle-to-hexagon-transformation}
\end{subfigure}

\caption{The honeycomb--triangle lattice with blue edges carrying Frobenius algebras and red edges carrying their common module. The tensor diagrams on its unit cell can be transformed to that on the triangle--honeycomb unit cell, by three steps of F-moves illustrated by the dashed circles. The F-moves between the triangle--honeycomb and honeycomb--triangle unit cells produce the generalized KW duality.}
\label{fig:hexagonal-lattice-and-fmove}

\end{minipage}
\par\medskip

In the isotropic Potts/RSOS realization, the generalized KW duality relates the critical points on the triangular and honeycomb lattice as
\begin{equation}
r_\Delta r_\hexagon = Q^{-1},
\end{equation}
where $Q = d_{\A_1}/d_{\A_0}$ is the ratio between the quantum dimensions of the competing algebras. %
This is exactly the standard triangular-honeycomb Potts duality relation~\cite{Burkhardt1978Exact} and its RSOS extension~\cite{Richard_2005_RSOS_Potts}.

\begin{figure*}[t]
\centering
\includegraphics[width=0.8\textwidth]{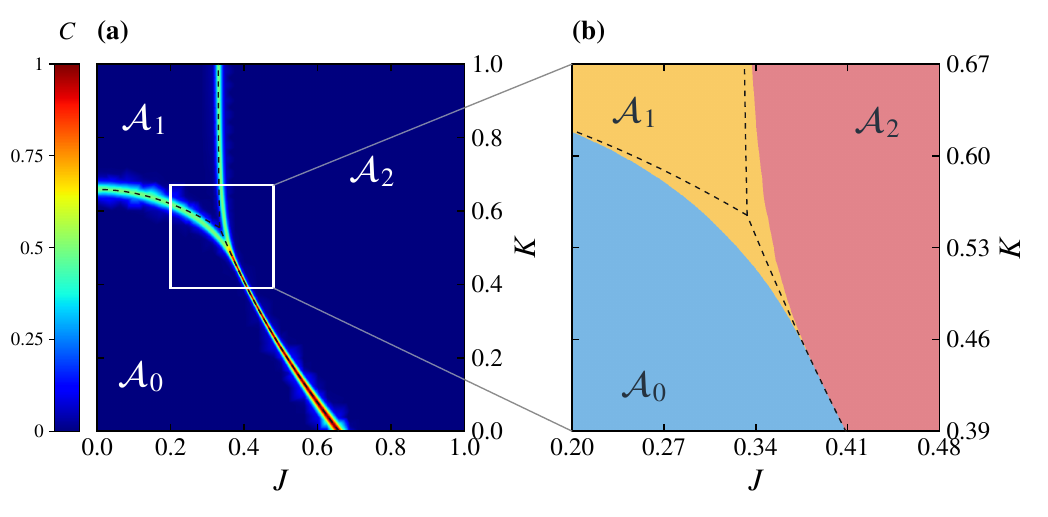}
\caption{Numerical phase diagram of the honeycomb-lattice Ashkin--Teller model in the $(J, K)$ parameter space compared with analytical predictions. (a) Color map of the effective central charge $C_{\mathrm{eff}}$ evaluated at the fifth RG step. The white solid rectangle outlines the zoomed-in window displayed in (b). (b) Phase regions $\mathcal{A}_0$, $\mathcal{A}_1$, and $\mathcal{A}_2$ identified by the fixed-point algebra to which the RG tensor flows. In both panels, the dashed curves denote the analytical equal-distance predictions \eqref{Eq:honeyATphase}. }
\label{fig:at-hon}
\end{figure*}

For the AT model, dualizing the phase boundary lines on the triangular lattice Eq.~\eqref{Eq:triangleATphase}, we obtain its analytical phase boundaries on the honeycomb lattice:
\begin{equation}
\begin{split}
    &\A_0 \text{--} \A_2:\qquad
    e^{-4K}+e^{-2K}\cosh(2J)=\sinh^2(2J),\\
    &\A_0 \text{--} \A_1:\qquad
    e^{-2K}=(2-\sqrt{3})\cosh(2J),\\
    &\A_1 \text{--} \A_2:\qquad
    e^{-6K}=\cosh(2J)\left[2\cosh^2(2J)-3\right].
\end{split}
\label{Eq:honeyATphase}
\end{equation}
The $A_0\text{--}A_2$ relation recovers the known self-dual line~\cite{AT-critical-exact-1979}, while
the other two are analytical predictions from the equal-distance ansatz. Notice that a general duality between the triangular and honeycomb AT models is previously known~\cite{Lottini2010AT,Huang2013hintermann}, and it is a special case of the generalized KW duality in the strange correlator via F-moves, analogous to the case for square lattices \cite{aasen2020topologicaldefectslatticedualities,2D_CFT_Factory}. The calculation details of the duality can be found in the Appendix~\ref{app:honeycomb-at-mapping}. The phase boundary lines Eq.~\eqref{Eq:honeyATphase} are again checked against the RG numerics in Fig.~\ref{fig:at-hon}.

\section{Modified anyon-competition ansatz for kagome lattice}
The kagome lattice is a two-dimensional network of corner-sharing triangles and hexagonal plaquettes, illustrated in Fig.~\ref{fig:kagome-construction}(a), with applications in frustrated quantum magnetism, electrically
controllable antiferromagnetic spintronics, and flat-band photonics
~\cite{Han2012Kagome,Tsai2020KagomeSpintronics,
Zong2016KagomePhotonics}.

The kagome lattice models are dual to triangular lattice models ~\cite{Wu1976Duality,Koteck__2008}, with a crucial difference that the upward and downward pointing triangles are distinguished, and they are assigned separate local weights (See the Appendix~\ref{App:kagome-to-triangle} for a detailed introduction. Roughly speaking, the map is obtained by first dualizing the kagome lattice to the diced lattice and then summing over the isolated deg-3 vertices). 

To accommodate two different sets of competition weights and three-body interactions, we modify Fig.~\ref{fig:triangle-honey} by adding a module bubble to each algebra edge to divide the lattice into upward and downward pointing triangles. The modified triangle-hexagon lattice is shown in Fig.~\ref{fig:kagome-construction}(b). We denote the interaction parameters around the ``up'' triangle algebra by $\{\mathbf{r}_{1\Delta},\mathbf{r}_{2\Delta},\mathbf{r}_{3\Delta},\phi_\Delta \}$ and correspondingly $\{\mathbf{r}_{1\nabla},\mathbf{r}_{2\nabla},\mathbf{r}_{3\nabla},\phi_\nabla\}$ for the ``down'' triangles. The local tensor blocks on the upward and downward triangles now read:

\begin{equation}
\begin{aligned}
&\left\langle  \vcenter{\hbox{%
  \begin{tikzpicture}[scale=0.56,baseline={(0,-0.02)}]
    \coordinate (c1) at (90:0.62);
    \coordinate (c2) at (210:0.62);
    \coordinate (c3) at (330:0.62);
    \coordinate (o1) at (90:1.58);
    \coordinate (o2) at (210:1.58);
    \coordinate (o3) at (330:1.58);
    \draw[module] (c1)--(c2)--(c3)--cycle;
    \node[text=black,font=\scriptsize,inner sep=0pt]
      at (0,0.1) {$\phi_\Delta$};
    \draw[algebra] (c1)--(o1) node[channel,pos=0.5,right=1.5pt] {$\sum_i r_{1\Delta}^i \A_i$};
    \draw[algebra] (c2)--(o2) node[channel,pos=0.50,above left=-1pt] {$\sum_j r_{2\Delta}^j \A_j$};
    \draw[algebra] (c3)--(o3) node[channel,pos=0.50,above right=-1pt] {$\sum_k r_{3\Delta}^k \A_k$};
    \draw[module] (o1)--++(60:0.56);
    \draw[module] (o1)--++(120:0.56);
    \draw[module] (o2)--++(180:0.56);
    \draw[module] (o2)--++(240:0.56);
    \draw[module] (o3)--++(0:0.56);
    \draw[module] (o3)--++(-60:0.56);
  \end{tikzpicture}}} \right|
  \\[2pt] 
  &\quad =\sum_{i,j,k} r^i_{1\Delta} r^j_{2\Delta} r^k_{3\Delta} \phi^\Delta_{ijk} \left\langle  \vcenter{\hbox{%
  \begin{tikzpicture}[scale=0.56,baseline={(0,-0.02)}]
    \coordinate (c1) at (90:0.62);
    \coordinate (c2) at (210:0.62);
    \coordinate (c3) at (330:0.62);
    \coordinate (o1) at (90:1.58);
    \coordinate (o2) at (210:1.58);
    \coordinate (o3) at (330:1.58);
    \draw[module] (c1)--(c2)--(c3)--cycle;
    \draw[algebra] (c1)--(o1) node[channel,pos=0.50,right=1.5pt] {$\A_i$};
    \draw[algebra] (c2)--(o2) node[channel,pos=0.50,above left=-1pt] {$\A_j$};
    \draw[algebra] (c3)--(o3) node[channel,pos=0.50,above right=-1pt] {$\A_k$};
    \draw[module] (o1)--++(60:0.56);
    \draw[module] (o1)--++(120:0.56);
    \draw[module] (o2)--++(180:0.56);
    \draw[module] (o2)--++(240:0.56);
    \draw[module] (o3)--++(0:0.56);
    \draw[module] (o3)--++(-60:0.56);
  \end{tikzpicture}}}\right|,
  \label{eq:kagome-unit-cell-up}
\end{aligned}
\end{equation}

\begin{equation}
\begin{aligned}
&\left\langle
\vcenter{\hbox{%
  \begin{tikzpicture}[scale=0.56,baseline={(0,-0.02)}]
    \coordinate (c1) at (270:0.62);
    \coordinate (c2) at (30:0.62);
    \coordinate (c3) at (150:0.62);

    \coordinate (o1) at (270:1.58);
    \coordinate (o2) at (30:1.58);
    \coordinate (o3) at (150:1.58);

    \draw[module] (c1)--(c2)--(c3)--cycle;
    \node[text=black,font=\scriptsize,inner sep=0pt]
      at (0,0) {$\phi_{\nabla}$};

    \draw[algebra] (c1)--(o1)
      node[channel,pos=0.50,right=1.5pt]
      {$\sum_l r_{1\nabla}^{l}\A_l$};

    \draw[algebra] (c2)--(o2)
      node[channel,pos=0.50,below right=-1pt]
      {$\sum_m r_{2\nabla}^{m}\A_m$};

    \draw[algebra] (c3)--(o3)
      node[channel,pos=0.50,below left=-1pt]
      {$\sum_n r_{3\nabla}^{n}\A_n$};

    \draw[module] (o1)--++(240:0.56);
    \draw[module] (o1)--++(300:0.56);

    \draw[module] (o2)--++(0:0.56);
    \draw[module] (o2)--++(60:0.56);

    \draw[module] (o3)--++(180:0.56);
    \draw[module] (o3)--++(120:0.56);
  \end{tikzpicture}%
}}
\right|
\\[2pt]
&\quad =
\sum_{l,m,n}
r_{1\nabla}^{l}
r_{2\nabla}^{m}
r_{3\nabla}^{n}
\phi^{\nabla}_{lmn}
\left\langle
\vcenter{\hbox{%
  \begin{tikzpicture}[scale=0.56,baseline={(0,-0.02)}]
    \coordinate (c1) at (270:0.62);
    \coordinate (c2) at (30:0.62);
    \coordinate (c3) at (150:0.62);

    \coordinate (o1) at (270:1.58);
    \coordinate (o2) at (30:1.58);
    \coordinate (o3) at (150:1.58);

    \draw[module] (c1)--(c2)--(c3)--cycle;

    \draw[algebra] (c1)--(o1)
      node[channel,pos=0.50,right=1.5pt]
      {$\A_l$};

    \draw[algebra] (c2)--(o2)
      node[channel,pos=0.50,below right=-1pt]
      {$\A_m$};

    \draw[algebra] (c3)--(o3)
      node[channel,pos=0.50,below left=-1pt]
      {$\A_n$};

    \draw[module] (o1)--++(240:0.56);
    \draw[module] (o1)--++(300:0.56);

    \draw[module] (o2)--++(0:0.56);
    \draw[module] (o2)--++(60:0.56);

    \draw[module] (o3)--++(180:0.56);
    \draw[module] (o3)--++(120:0.56);
  \end{tikzpicture}%
}}
\right|.
\end{aligned}
\label{eq:kagome-unit-cell-down}
\end{equation}
These two local tensor blocks constitute the global competing condensate on the bubbled triangle-honeycomb lattice, which can be used to reconstruct the statistical models on kagome lattice. 

A similar equal-distance competition condition applies on the smallest unit cell of the bubbled triangle-honeycomb lattice, shown in Fig.~\ref{fig:kagome-construction}(c). The local competing condensate on this unit cell carries both the ``up" triangle parameters from the central triangle and the ``down" triangle parameters from the three outer edges. The equal-distance condition then equates the inner product between the competition ansatz and the gapped boundary local block with Frobenius algebra $A_i$ on each edge, predicting critical points on kagome lattice.

\definecolor{EWAlgBlue}{RGB}{55,130,220}
\definecolor{EWModRed}{RGB}{240,105,105}

\tikzset{
  ewalgebra/.style={
    draw=EWAlgBlue,
    line width=1.15pt,
    line cap=round,
    line join=round
  },
  ewmodule/.style={
    draw=EWModRed,
    line width=1.15pt,
    line cap=round,
    line join=round
  },
  ewbubble/.style={
    draw=EWModRed,
    line width=1.15pt,
    line cap=round
  },
  kagomeedge/.style={
    draw=black,
    line width=.65pt,
    line cap=round,
    line join=round
  },
  kagomevertex/.style={
    circle,
    fill=black,
    draw=black,
    inner sep=.62pt,
    line width=.2pt
  },
}

\def\EWPlainKagome{%
  \def\EWKh{0.8660254}%

  \foreach \i in {0,...,2}
    \coordinate (K0-\i) at ({3.5+2*\i},{0*\EWKh});

  \foreach \i in {0,...,7}
    \coordinate (K1-\i) at ({2+\i},{-1*\EWKh});

  \foreach \i in {0,...,3}
    \coordinate (K2-\i) at ({2.5+2*\i},{-2*\EWKh});

  \foreach \i in {0,...,9}
    \coordinate (K3-\i) at ({1+\i},{-3*\EWKh});

  \foreach \i in {0,...,4}
    \coordinate (K4-\i) at ({1.5+2*\i},{-4*\EWKh});

  \foreach \i in {0,...,11}
    \coordinate (K5-\i) at ({\i},{-5*\EWKh});

  \foreach \i in {0,...,5}
    \coordinate (K6-\i) at ({0.5+2*\i},{-6*\EWKh});

  \foreach \i in {0,...,11}
    \coordinate (K7-\i) at ({\i},{-7*\EWKh});

  \foreach \i in {0,...,4}
    \coordinate (K8-\i) at ({1.5+2*\i},{-8*\EWKh});

  \foreach \i in {0,...,9}
    \coordinate (K9-\i) at ({1+\i},{-9*\EWKh});

  \foreach \i in {0,...,3}
    \coordinate (K10-\i) at ({2.5+2*\i},{-10*\EWKh});

  \foreach \i in {0,...,7}
    \coordinate (K11-\i) at ({2+\i},{-11*\EWKh});

  \foreach \i in {0,...,2}
    \coordinate (K12-\i) at ({3.5+2*\i},{-12*\EWKh});

  \foreach \row/\last in {1/6,3/8,5/10,7/10,9/8,11/6}{%
    \foreach \i in {0,...,\last}{%
      \pgfmathtruncatemacro{\j}{\i+1}%
      \draw[kagomeedge] (K\row-\i)--(K\row-\j);
    }%
  }%

  \foreach \i in {0,...,2}{%
    \pgfmathtruncatemacro{\a}{2*\i+1}%
    \pgfmathtruncatemacro{\b}{2*\i+2}%
    \draw[kagomeedge]
      (K0-\i)--(K1-\a)
      (K0-\i)--(K1-\b);
  }%

  \foreach \i in {0,...,3}{%
    \pgfmathtruncatemacro{\a}{2*\i}%
    \pgfmathtruncatemacro{\b}{2*\i+1}%
    \pgfmathtruncatemacro{\c}{2*\i+1}%
    \pgfmathtruncatemacro{\d}{2*\i+2}%
    \draw[kagomeedge]
      (K2-\i)--(K1-\a)
      (K2-\i)--(K1-\b)
      (K2-\i)--(K3-\c)
      (K2-\i)--(K3-\d);
  }%

  \foreach \i in {0,...,4}{%
    \pgfmathtruncatemacro{\a}{2*\i}%
    \pgfmathtruncatemacro{\b}{2*\i+1}%
    \pgfmathtruncatemacro{\c}{2*\i+1}%
    \pgfmathtruncatemacro{\d}{2*\i+2}%
    \draw[kagomeedge]
      (K4-\i)--(K3-\a)
      (K4-\i)--(K3-\b)
      (K4-\i)--(K5-\c)
      (K4-\i)--(K5-\d);
  }%

  \foreach \i in {0,...,5}{%
    \pgfmathtruncatemacro{\a}{2*\i}%
    \pgfmathtruncatemacro{\b}{2*\i+1}%
    \draw[kagomeedge]
      (K6-\i)--(K5-\a)
      (K6-\i)--(K5-\b)
      (K6-\i)--(K7-\a)
      (K6-\i)--(K7-\b);
  }%

  \foreach \i in {0,...,4}{%
    \pgfmathtruncatemacro{\a}{2*\i+1}%
    \pgfmathtruncatemacro{\b}{2*\i+2}%
    \pgfmathtruncatemacro{\c}{2*\i}%
    \pgfmathtruncatemacro{\d}{2*\i+1}%
    \draw[kagomeedge]
      (K8-\i)--(K7-\a)
      (K8-\i)--(K7-\b)
      (K8-\i)--(K9-\c)
      (K8-\i)--(K9-\d);
  }%

  \foreach \i in {0,...,3}{%
    \pgfmathtruncatemacro{\a}{2*\i+1}%
    \pgfmathtruncatemacro{\b}{2*\i+2}%
    \pgfmathtruncatemacro{\c}{2*\i}%
    \pgfmathtruncatemacro{\d}{2*\i+1}%
    \draw[kagomeedge]
      (K10-\i)--(K9-\a)
      (K10-\i)--(K9-\b)
      (K10-\i)--(K11-\c)
      (K10-\i)--(K11-\d);
  }%

  \foreach \i in {0,...,2}{%
    \pgfmathtruncatemacro{\a}{2*\i+1}%
    \pgfmathtruncatemacro{\b}{2*\i+2}%
    \draw[kagomeedge]
      (K12-\i)--(K11-\a)
      (K12-\i)--(K11-\b);
  }%

  \foreach \row/\last in {
    0/2,1/7,2/3,3/9,4/4,5/11,6/5,
    7/11,8/4,9/9,10/3,11/7,12/2
  }{%
    \foreach \i in {0,...,\last}{%
      \node[kagomevertex] at (K\row-\i) {};
    }%
  }%
}

\def\EWModifiedKagomeLattice{%
  \def\EWTriR{.19}%
  \def\EWCellR{1.05}%
  \def\EWOuterL{.30}%
  \def\EWBubbleR{.115}%

  \pgfmathsetmacro{\EWOuterR}{\EWCellR+\EWTriR+\EWOuterL}%
  \pgfmathsetmacro{\EWEdgeL}{\EWCellR-2*\EWTriR}%
  \pgfmathsetmacro{\EWNear}{.5-\EWBubbleR/\EWEdgeL}%
  \pgfmathsetmacro{\EWFar}{.5+\EWBubbleR/\EWEdgeL}%

  \foreach \k in {0,...,5}{%
    \pgfmathsetmacro{\EWAngle}{90-60*\k}%
    \begin{scope}[shift={(\EWAngle:\EWCellR)},rotate=\EWAngle]
      \coordinate (ewO\k) at (0:\EWTriR);
      \coordinate (ewA\k) at (120:\EWTriR);
      \coordinate (ewB\k) at (240:\EWTriR);
    \end{scope}
    \coordinate (ewT\k) at (\EWAngle:\EWOuterR);
  }%

  \foreach \k in {0,...,5}{%
    \pgfmathtruncatemacro{\EWNext}{mod(\k+1,6)}%

    \draw[ewalgebra]
      (ewB\k)--($(ewB\k)!\EWNear!(ewA\EWNext)$);
    \draw[ewalgebra]
      ($(ewB\k)!\EWFar!(ewA\EWNext)$)--(ewA\EWNext);
    \draw[ewbubble]
      ($(ewB\k)!.5!(ewA\EWNext)$) circle[radius=\EWBubbleR];

    \draw[ewalgebra] (ewO\k)--(ewT\k);
    \draw[ewmodule] (ewO\k)--(ewA\k)--(ewB\k)--cycle;

    \pgfmathsetmacro{\EWAngle}{90-60*\k}%
    \begin{scope}[shift={(ewT\k)},rotate={\EWAngle-90}]
      \draw[ewbubble]
        (90:\EWBubbleR) ++(180:\EWBubbleR)
        arc[start angle=180,end angle=360,radius=\EWBubbleR];
    \end{scope}
  }%
}

\def\EWKagomeBlock{%
  \def\EWTriR{.22}%
  \def\EWEndR{1.40}%
  \def\EWJoinR{.81}%
  \def\EWBubbleR{.125}%
  \def\EWForkL{.24}%

  \pgfmathsetmacro{\EWNearR}{\EWJoinR-\EWBubbleR}%
  \pgfmathsetmacro{\EWFarR}{\EWJoinR+\EWBubbleR}%

  \draw[ewmodule]
    (90:\EWTriR)--(210:\EWTriR)--(330:\EWTriR)--cycle;

  \foreach \EWAngle in {90,210,330}{%
    \draw[ewalgebra]
      (\EWAngle:\EWTriR)--(\EWAngle:\EWNearR);
    \draw[ewalgebra]
      (\EWAngle:\EWFarR)--(\EWAngle:\EWEndR);
    \draw[ewbubble]
      (\EWAngle:\EWJoinR) circle[radius=\EWBubbleR];
    \draw[ewmodule]
      (\EWAngle:\EWEndR)
      ++({\EWAngle-30}:\EWForkL)--(\EWAngle:\EWEndR)
      --++({\EWAngle+30}:\EWForkL);
  }%
}

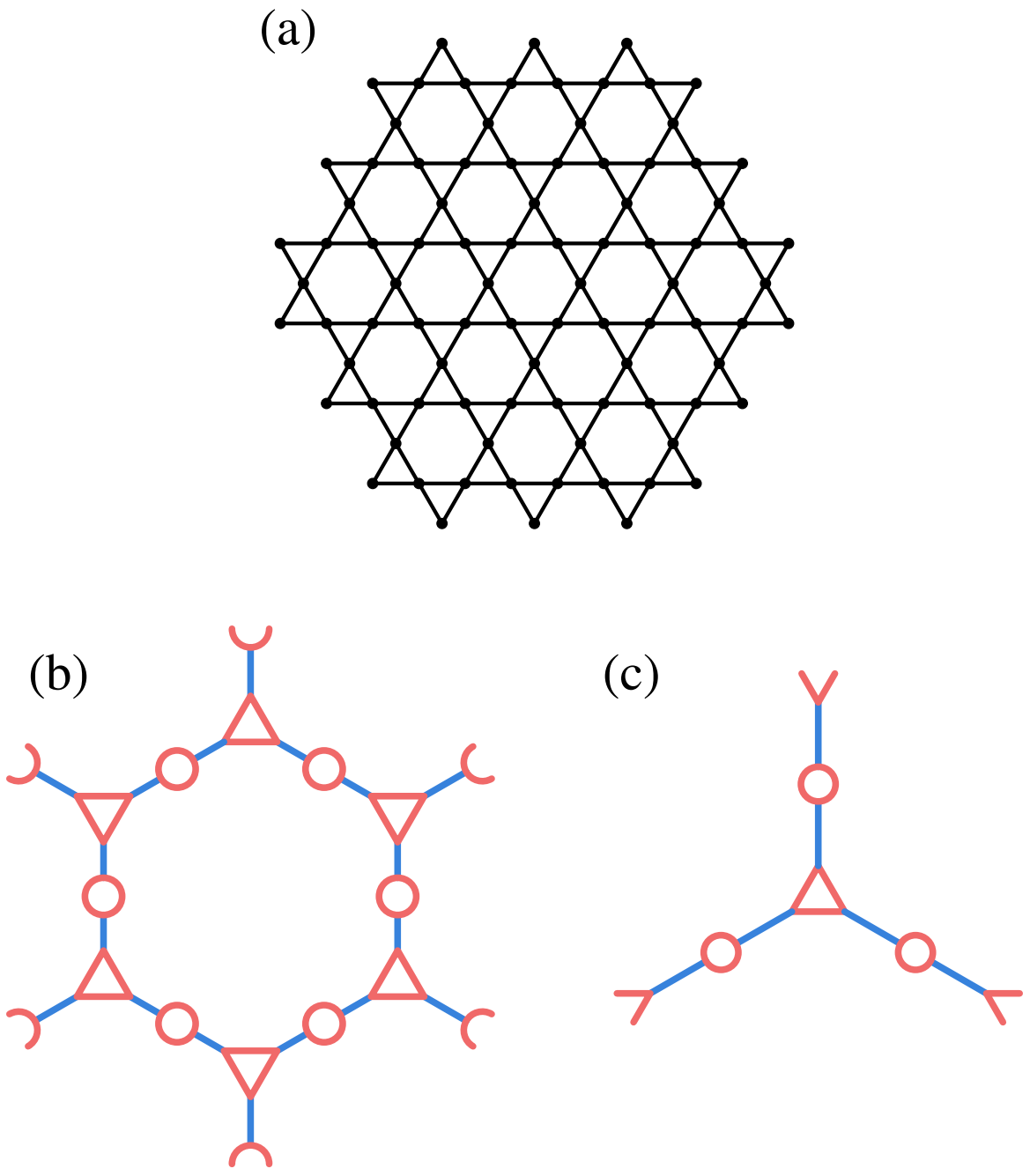
\begin{figure}[htbp]
\centering
\resizebox{0.96\columnwidth}{!}{%
  \begin{tikzpicture}
    \path[use as bounding box]
      (-3.35,-1.70) rectangle (3.35,5.55);

    \begin{scope}[shift={(-1.54,5.12)},scale=.28]
      \EWPlainKagome
    \end{scope}
    \node[font=\small,anchor=north west] at (-1.78,5.44) {(a)};

    \begin{scope}[shift={(-1.72,-.05)},scale=.98]
      \EWModifiedKagomeLattice
    \end{scope}
    \node[font=\small,anchor=north west] at (-3.18,1.53) {(b)};

    \begin{scope}[shift={(1.72,-.05)},scale=.84]
      \EWKagomeBlock
    \end{scope}
    \node[font=\small,anchor=north west] at (.30,1.53) {(c)};
  \end{tikzpicture}%
}
\caption{%
(a) The kagome lattice.
(b) The modified triangle-honeycomb lattice with a module bubble inserted to every edge. The bubbles divide the lattice into upward and downward pointing triangles, accommodating different sets of parameters respectively. 
(c) Local equal-distance unit cell. For the local competing condensate, the central triangle carries the ``up" triangle parameters, while the outer edges carry the ``down" triangle parameters.
}
\label{fig:kagome-construction}
\end{figure}

\textit{Potts model on kagome lattice. } The $Q$-state Potts model on kagome lattice can be mapped to a triangular lattice too.  As discussed above, the resultant model has distinct local weights around ``up'' and ``down'' triangles. The model parameters are again doubled $\{A_\Delta,B_\Delta,C_\Delta\}$ and $\{A_\nabla,B_\nabla,C_\nabla\}$. Mapped to the strange correlator, the competition still takes place between $\A_0 = 0$ and $\A_1 = \bigoplus_{g=0}^{Q-1}g$ in $\text{Vec}_{Z_Q}$ discussed before. The mapping of couplings to our competition parameters takes the same form as Eq.~\eqref{eq:potts mapping} for each type of triangle. The equal-distance condition on the unit cell in Fig.~\ref{fig:kagome-construction}(c) produces 
\begin{equation}
\begin{split}
&(A_\Delta+3B_\Delta+C_\Delta)(A_\nabla+3B_\nabla+C_\nabla)\\
&\quad
-3(A_\Delta+B_\Delta)(A_\nabla+B_\nabla)+(2-Q)A_\Delta A_\nabla
=0
\end{split}
\label{Eq:Kagome_potts}
\end{equation}
which recovers precisely Wu's homogeneity prediction on kagome Potts ~\cite{Wu_2010_kagome_1}. (The mapping between variables is detailed in Appendix~\ref{app:kagome-potts-rsos-mapping}.) Notice that numerical studies have shown that Eq.~\eqref{Eq:Kagome_potts} generally deviates from the exact critical manifolds by errors of $10^{-4} -10^{-5}$~\cite{Ding2010critical}. However, it is already a very accurate analytical approximation, and we believe that the accuracy can be improved by increasing the size of the unit cell. This direction is left for future investigation.

\begin{figure*}[t]
\centering
\begin{subfigure}[t]{0.36\textwidth}
  \centering
  \includegraphics[width=\linewidth]{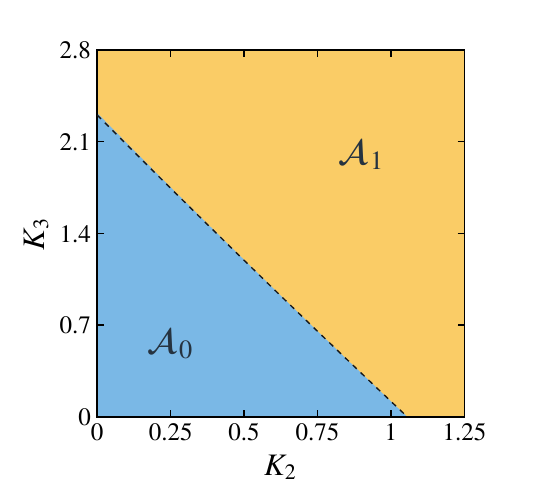}
  \caption{}
  \label{fig:potts-kag-q3}
\end{subfigure}
\begin{subfigure}[t]{0.36\textwidth}
  \centering
  \includegraphics[width=\linewidth]{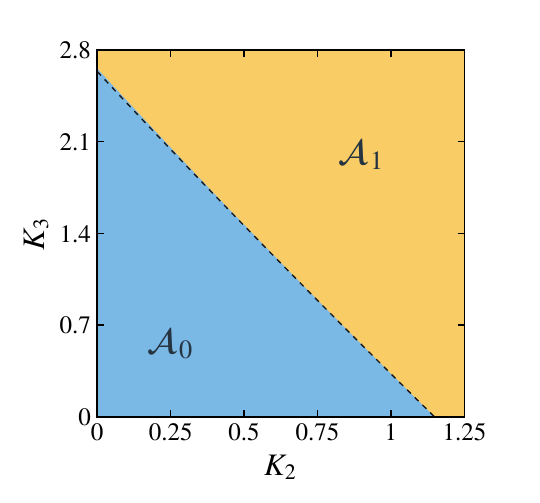}
  \caption{}
  \label{fig:potts-kag-q4}
\end{subfigure}
\caption{Isotropic kagome Potts phase diagrams for (a) $Q=3$ and (b) $Q=4$ in the $(K_2,K_3)$ plane. The blue and yellow regions correspond to the disordered ($\mathcal{A}_0$) and ordered ($\mathcal{A}_1$) phases determined by RG flows. Black dashed curves denote the analytical predictions from Eq.~\eqref{Eq:Kagome_potts}.}
\label{fig:potts-kag}
\end{figure*}

As a further test of Eq.~\eqref{Eq:Kagome_potts}, consider $Q=3,4$. It is customary to introduce the reparametrisation $A_\Delta=A_\nabla=e^{3K_2+K_3}-3e^{K_2}+2$, $B_\Delta=B_\nabla=Q(e^{K_2}-1)$, and $C_\Delta=C_\nabla=Q^2$ , where $K_2$ and $K_3$ are
isotropic couplings per kagome bond and per triangle in the kagome lattice.  Fig.~\ref{fig:potts-kag} compares the resulting analytical phase boundaries with numerical phase diagrams between the disordered ($\mathcal{A}_0$) and ordered ($\mathcal{A}_1$) phases in the $(K_2,K_3)$ plane. 

\textit{Ashkin-Teller model on kagome lattice.} Consider the isotropic AT model on kagome lattice with the same pair of parameters $J$ and $K$ on both upward and downward triangles. On the equivalent anyon competition ansatz, the competition is again between $\A_0 = 0$, $\A_1 = 0\oplus4$ and $\A_2 = 0\oplus2\oplus4$ with $M = 2$ in ${A}_5$. The upward and downward triangles can be assigned different algebra weight parameters while having identical three-body interactions, allowing for different distributions of the two-body couplings on shared edges between the two orientations.
(See the Appendix~\ref{app:kagome-at-mapping} for the detailed model mapping.)

Imposing the equal-distance condition on the modified unit cell, we obtain the following phase boundary lines:
\begin{equation}
\begin{aligned}
\A_0\text{--}\A_2:\quad
& (e^{8J}-1)^2 e^{8K}
\\
&\quad -4(e^{4J}+1)(e^{8J}+3)e^{4K}
\\
&\quad -4(e^{8J}+6e^{4J}+1)=0,
\\[1.2ex]
\A_0\text{--}\A_1:\quad
& e^{4K}
=\frac{2(3+2\sqrt{3})(e^{4J}+1)}
{e^{8J}+3},
\\[1.2ex]
\A_1\text{--}\A_2:\quad
& (e^{16J}-6e^{8J}-3)e^{8K}
=24e^{4J}.
\end{aligned}
\label{eq:kagome_AT_phase}
\end{equation}

\begin{figure*}[t]
\centering
\includegraphics[width=0.8\textwidth]{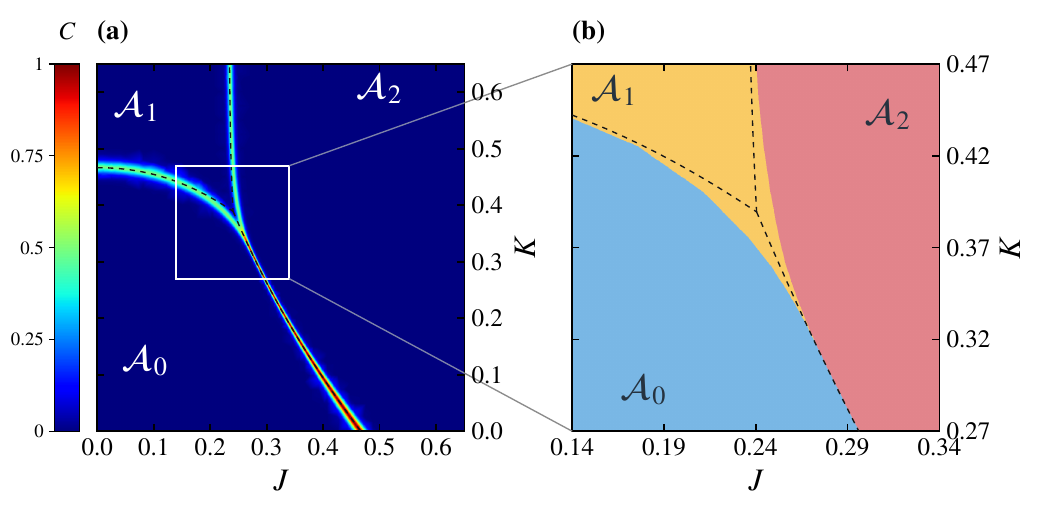}
\caption{Numerical phase diagram of the kagome-lattice Ashkin--Teller model in the $(J, K)$ parameter space compared with analytical predictions. (a) Color map of the effective central charge $C_{\mathrm{eff}}$ evaluated at the fifth RG step. The white solid rectangle outlines the zoomed-in window displayed in (b). (b) Phase regions $\mathcal{A}_0$, $\mathcal{A}_1$, and $\mathcal{A}_2$ identified by the fixed-point algebra to which the RG tensor flows. In both panels, the dashed curves denote the analytical equal-distance predictions \eqref{eq:kagome_AT_phase}. }
\label{fig:at-kag}
\end{figure*}

This is the first analytical prediction of the AT phase diagram on kagome lattice. When $J = K$, the $\A_0-\A_2$ line reduces to Wu's conjecture on 4-state Potts model critical point. The verification against RG numerics is in Fig.~\ref{fig:at-kag}.

\section{Conclusion}
We have formulated an equal-distance principle for competing anyon condensates that extends categorical predictions of phase boundaries beyond the square lattice. On triangular, honeycomb, and kagome lattices, it recovers various known exact transition manifolds, provides a categorical derivation of Wu’s approximate critical equation, and produces new analytical predictions for Ashkin–Teller models that match very well with numerical checks up to a small region near the tri-critical point. These results reiterate the predictive power of local condensate competition without requiring integrability or lattice self-duality. Exploring the behavior near tricritical points and developing perturbative corrections around the equal-distance ansatz are important directions that we leave for future work.

\section{Acknowledgments}
We thank Ce Shen for useful discussions.
LYH acknowledges the support of NSFC (Grant No. 11922502, 11875111). AJ acknowledges support from China Postdoctoral Science Foundation (Grant No. 2025M783402). ZY acknowledges the support of NSFC (Grants No. 12275004). We have used AI in improving the text of this manuscript, assisting with polynomial calculations and verification of results, and also improving codes and figures.

\clearpage
\onecolumngrid

\appendixtoctrue
\appendix
\setcounter{secnumdepth}{2} %

\begingroup
  \renewcommand{\tocname}{Contents of the Appendices}
  \tableofcontents
\endgroup

\section{Fusion categories, Frobenius algebras, and modules}
\label{app:categorical-data}

We briefly review the categorical data used in our
construction~\cite{2D_CFT_Factory}.
A unitary fusion category $\mathcal F$ has finitely many simple
objects $a,b,c,\ldots$, a tensor unit denoted by $0$, and a dual
object $a^*$ for each $a$. Their quantum dimensions are denoted by $d_a$. Their fusion rules satisfy
\begin{equation}
a\otimes b  =  \bigoplus_c N_{ab}^{c}\,c,
\label{eq:app-fusion-data}
\end{equation}
where $N_{ab}^{c}$ is an integer called the fusion multiplicity. The two fusion bases
associated with $(a\otimes b)\otimes c$ and
$a\otimes(b\otimes c)$ are related by unitary $F$-matrices.
The $F$-matrices obey the pentagon identity
and implement the local recoupling moves of the string-net
construction.

A dagger Frobenius algebra in $\mathcal F$ is an object
$\mathcal A=\bigoplus_a n_a a$, with nonnegative integer
multiplicities $n_a$, equipped with an associative multiplication
$\mu:\mathcal A\otimes\mathcal A\to\mathcal A$ and a unit
$\eta:0\to\mathcal A$. The coproduct and counit are
$\mu^\dagger$ and $\eta^\dagger$, respectively, where $\dagger$
denotes the adjoint. The Frobenius compatibility condition is
\begin{equation}
\begin{aligned}
\mu^\dagger\circ\mu
&=(\mu\otimes\mathrm{id}_{\mathcal A})
  \circ(\mathrm{id}_{\mathcal A}\otimes\mu^\dagger)\\
&=(\mathrm{id}_{\mathcal A}\otimes\mu)
  \circ(\mu^\dagger\otimes\mathrm{id}_{\mathcal A}).
\end{aligned}
\label{eq:app-frobenius}
\end{equation}
Here $\mathrm{id}_X$ denotes the identity morphism on $X$; We use connected, special algebras: $n_0=1$ and
$\mu\circ\mu^\dagger=d_{\mathcal A}\mathrm{id}_{\mathcal A}$,
where the quantum dimension $d_{\mathcal A}=\sum_a n_a d_a$.
These algebra data specify the gapped boundary tensors used
in our construction.

A right $\mathcal A$-module is an object $M=\bigoplus_x m_x x$,
with nonnegative integer multiplicities $m_x$, together with
an action $\rho:M\otimes\mathcal A\to M$ satisfying
\begin{equation}
\begin{aligned}
\rho\circ(\rho\otimes\mathrm{id}_{\mathcal A})
&=\rho\circ(\mathrm{id}_M\otimes\mu),\\
\rho\circ(\mathrm{id}_M\otimes\eta)&=\mathrm{id}_M.
\end{aligned}
\label{eq:app-module-action}
\end{equation}
Thus, successive algebra actions agree with their multiplication,
and the unit acts trivially. For competing algebras $\mathcal A_i$,
a common module means that the same object $M$ carries a chosen
action $\rho_i:M\otimes\mathcal A_i\to M$ for each $i$.
The components of these actions supply the local tensors at
vertices joining one algebra edge and two module edges in
our ansatz.

\section{Calculation details for the equal-distance ansatz}
\label{app:equal-distance}

We explain the calculation details for the equal-distance categorical trace. The local tensor block of the competing condensate decomposes into a linear combination of fusion diagrams $\ket{ijk}$, where

\begin{center}
\begin{minipage}{\linewidth}
\centering
\begin{tikzpicture}[
  every node/.style={inner sep=1.5pt},
  meetlabel/.style={font=\footnotesize,text=AlgBlue,inner sep=0.8pt}
]
  \def\MeetTriR{0.30}
  \def\MeetLegR{1.12}
  \def\MeetForkL{0.35}
  \def\MeetBare#1#2#3{%
    \draw[module] (90:\MeetTriR)--(210:\MeetTriR)
      --(330:\MeetTriR)--cycle;
    \draw[algebra] (90:\MeetTriR)--(90:\MeetLegR)
      node[meetlabel,pos=0.5,right=0pt] {$#1$};
    \draw[algebra] (210:\MeetTriR)--(210:\MeetLegR)
      node[meetlabel,pos=0.5,above left=0pt] {$#2$};
    \draw[algebra] (330:\MeetTriR)--(330:\MeetLegR)
      node[meetlabel,pos=0.5,above right=0pt] {$#3$};
    \foreach \ang in {90,210,330}{
      \draw[module] (\ang:\MeetLegR)
        ++({\ang-30}:\MeetForkL)--(\ang:\MeetLegR)
        --++({\ang+30}:\MeetForkL);
    }
  }
  \def\MeetBubbles{%
      \def\MeetBlueL{0.68}
      \def\MeetBubbleR{0.17}
      \pgfmathsetmacro{\MeetNearR}{\MeetTriR+\MeetBlueL}
      \pgfmathsetmacro{\MeetCenterR}{\MeetNearR+\MeetBubbleR}
      \pgfmathsetmacro{\MeetFarR}{\MeetNearR+2*\MeetBubbleR}
      \pgfmathsetmacro{\MeetEndR}{\MeetFarR+\MeetBlueL}
      \draw[module] (90:\MeetTriR)--(210:\MeetTriR)
        --(330:\MeetTriR)--cycle;
      \foreach \ang/\labanchor in {
        90/west,210/south east,330/south west}{
        \draw[algebra] (\ang:\MeetTriR)--(\ang:\MeetNearR)
          node[meetlabel,pos=0.5,anchor=\labanchor] {$A_0+r_-A_1$};
        \draw[algebra] (\ang:\MeetFarR)--(\ang:\MeetEndR)
          node[meetlabel,pos=0.5,anchor=\labanchor] {$A_0+r_+A_1$};
        \draw[module] (\ang:\MeetCenterR) circle[radius=\MeetBubbleR];
        \draw[module] (\ang:\MeetEndR)
          ++({\ang-30}:\MeetForkL)--(\ang:\MeetEndR)
          --++({\ang+30}:\MeetForkL);
      }
  }

  \node at (90:1.90) {$\displaystyle
    |ijk\rangle\coloneqq \left|\vcenter{\hbox{%
      \begin{tikzpicture}[scale=0.96]
        \MeetBare{\A_i}{\A_j}{\A_k}
      \end{tikzpicture}%
    }}\right\rangle$};

\end{tikzpicture}\par
\label{fig:kagome-meet-expansion}
\end{minipage}
\end{center}
The calculation of the equal-distance condition involves linear combinations of categorical inner products between $\ket{ijk}$ and $\ket{lll}$. 

The main property relevant to the calculation is the module associativity relation:
\begin{equation}
\begin{tikzpicture}[
  x=1cm,y=1cm,
  baseline={([yshift=-.5ex]current bounding box.center)},
  ewalgebra/.style={
    draw=EWAlgBlue,
    line width=1.15pt,
    line cap=round,
    line join=round
  },
  ewmodule/.style={
    draw=EWModRed,
    line width=1.15pt,
    line cap=round,
    line join=round
  },
  every node/.style={font=\small,inner sep=1.5pt}
]
  \begin{scope}
    \coordinate (m)   at (-1,0);
    \coordinate (a)   at (0,0);
    \coordinate (b)   at (1,0);
    \coordinate (v)   at (.5,.72);
    \coordinate (w)   at (0,1.45);
    \coordinate (out) at (0,2.05);

    \draw[ewalgebra] (a)--(v)--(b);
    \draw[ewalgebra] (v)--(w)
      node[midway,right=2pt,text=EWAlgBlue] {$\mathcal A$};
    \draw[ewmodule] (m)--(w)--(out);

    \node[below,text=EWModRed]  at (m)   {$M$};
    \node[below,text=EWAlgBlue] at (a)   {$\mathcal A$};
    \node[below,text=EWAlgBlue] at (b)   {$\mathcal A$};
    \node[above,text=EWModRed]  at (out) {$M$};
  \end{scope}

  \node[font=\normalsize] at (1.9,1.05) {$=$};

  \begin{scope}[xshift=3.8cm]
    \coordinate (m)   at (-1,0);
    \coordinate (a)   at (0,0);
    \coordinate (b)   at (1,0);
    \coordinate (v)   at (-.5,.72);
    \coordinate (w)   at (0,1.45);
    \coordinate (out) at (0,2.05);

    \draw[ewmodule] (m)--(v);
    \draw[ewmodule] (v)--(w)
      node[midway,left=2pt,text=EWModRed] {$M$};
    \draw[ewmodule] (w)--(out);
    \draw[ewalgebra] (a)--(v) (b)--(w);

    \node[below,text=EWModRed]  at (m)   {$M$};
    \node[below,text=EWAlgBlue] at (a)   {$\mathcal A$};
    \node[below,text=EWAlgBlue] at (b)   {$\mathcal A$};
    \node[above,text=EWModRed]  at (out) {$M$};
  \end{scope}
\end{tikzpicture}
\label{eq:module-associativity}
\end{equation}
In the examples considered in the main text, the calculations can be simplified substantially using subalgebra relations. In fact, we will assume that the competing algebras form a chain of subalgebras, that is, $\A_0 \subset \A_1 \subset A_2 \subset \cdots$. This is the case for the main-text examples, namely the Potts, RSOS and AT models. There is another important subalgebra compatibility condition satisfied by the main-text examples, which will be used in the following computation: 
\begin{equation}
\begin{tikzpicture}[
  x=1cm,y=1cm,
  baseline={([yshift=-.5ex]current bounding box.center)},
  ewalgebra/.style={
    draw=EWAlgBlue,
    line width=1.15pt,
    line cap=round,
    line join=round
  },
  ewmodule/.style={
    draw=EWModRed,
    line width=1.15pt,
    line cap=round,
    line join=round
  },
  every node/.style={font=\small,inner sep=1.5pt}
]
  \begin{scope}
    \coordinate (m)   at (-.9,0);
    \coordinate (a)   at (.9,0);
    \coordinate (w)   at (0,1.4);
    \coordinate (out) at (0,2);

    \draw[ewmodule] (m)--(w)--(out);
    \draw[ewalgebra] (a)--(w);

    \node[below,text=EWModRed]  at (m)   {$M$};
    \node[below,text=EWAlgBlue] at (a)   {$\mathcal A_0$};
    \node[above,text=EWModRed]  at (out) {$M$};
  \end{scope}

  \node[font=\normalsize] at (1.65,1) {$=$};

  \begin{scope}[xshift=3.3cm]
    \coordinate (m)   at (-.9,0);
    \coordinate (a)   at (.9,0);
    \coordinate (inc) at (.45,.7);
    \coordinate (w)   at (0,1.4);
    \coordinate (out) at (0,2);

    \draw[ewmodule] (m)--(w)--(out);
    \draw[ewalgebra] (a)--(inc);
    \draw[ewalgebra] (inc)--(w)
      node[midway,right=2pt,text=EWAlgBlue]
      {$\mathcal A_1$};

    \fill[EWAlgBlue] (inc) circle[radius=1.5pt];
    \node[right=4pt,text=EWAlgBlue,font=\scriptsize]
      at (inc) {$\iota_{01}$};

    \node[below,text=EWModRed]  at (m)   {$M$};
    \node[below,text=EWAlgBlue] at (a)   {$\mathcal A_0$};
    \node[above,text=EWModRed]  at (out) {$M$};
  \end{scope}
\end{tikzpicture}
\label{eq:subalgebra-module-compatibility}
\end{equation}
Notice that $\iota_{01}: \A_0 \to \A_1$ is the inclusion morphism. This compatibility relation states that fusing a smaller algebra to the module is the same as first including it in a larger algebra and then fusing it to the module. If there are no subalgebra relations among the competing algebras, we will have to decompose the fusion diagrams into simple objects and compute specific $F$-moves. In the examples satisfying the subalgebra relations, we can compute the categorical inner product simply as follows: 

\tikzset{
  ewctA/.style={
    draw=EWAlgBlue,
    line width=1.15pt,
    line cap=round,
    line join=round
  },
  ewctM/.style={
    draw=EWModRed,
    line width=1.15pt,
    line cap=round,
    line join=round
  },
  ewctlabel/.style={
    text=EWAlgBlue,
    font=\normalsize,
    inner sep=1pt
  }
}

\newcommand{\EWCTCellScale}{1.30}
\newcommand{\EWCTAlgebraScale}{1.20}

\newcommand{\EWCTCell}[1]{%
  \vcenter{\hbox{%
    \begin{tikzpicture}[
      x=1cm,
      y=1cm,
      scale=\EWCTCellScale
    ]

      \foreach \n/\ang in {1/90,2/210,3/330}{
        \coordinate (I\n) at (\ang:.40);
        \coordinate (O\n) at (\ang:1.72);
      }

      \draw[ewctM] (I1)--(I2)--(I3)--cycle;
      \draw[ewctM] (O1)--(O2)--(O3)--cycle;

\foreach \ang/\lab/\meet/\side/\anch in {%
  90/i/{\min(l,i)}/-1/west,%
  210/j/{\min(l,j)}/-1/east,%
  330/k/{\min(l,k)}/1/west%
}{
        \begin{scope}[rotate=\ang]

          \draw[ewctA] (.40,0)--(1.72,0);

          \ifnum#1=0\relax
            \path[ewctM,fill=white]
              (.83,0)
              .. controls (.96,.20) and (1.16,.20) ..
              (1.29,0)
              .. controls (1.16,-.20) and (.96,-.20) ..
              (.83,0)
              --cycle;
          \else
            \ifnum#1=1\relax
              \fill[EWAlgBlue]
                (1.06,0) circle[radius=1.4pt];
            \fi
          \fi

          \ifnum#1<2\relax
            \node[ewctlabel,anchor=\anch]
              at (.62,{.15*\side}) {$\lab$};

            \node[ewctlabel,anchor=\anch]
              at (1.35,{.1*\side}) {$l$};
          \else
            \node[ewctlabel,anchor=\anch]
              at (1.06,{.15*\side}) {$\meet$};
          \fi

        \end{scope}
      }

    \end{tikzpicture}%
  }}%
}

\newcommand{\EWCTTheta}[3]{%
  \vcenter{\hbox{%
    \begin{tikzpicture}[
      x=1cm,
      y=1cm,
      scale=\EWCTAlgebraScale
    ]

      \draw[ewctA]
        (-.65,0)
        .. controls (-.40,.72) and (.40,.72) ..
        (.65,0);

      \draw[ewctA]
        (-.65,0)--(.65,0);

      \draw[ewctA]
        (-.65,0)
        .. controls (-.40,-.72) and (.40,-.72) ..
        (.65,0);

      \fill[EWAlgBlue]
        (-.65,0) circle[radius=1.2pt];

      \fill[EWAlgBlue]
        (.65,0) circle[radius=1.2pt];

      \node[ewctlabel,anchor=south]
        at (0,.60) {$#1$};

      \node[ewctlabel,anchor=south]
        at (0,.035) {$#2$};

      \node[ewctlabel,anchor=north]
        at (0,-.60) {$#3$};

    \end{tikzpicture}%
  }}%
}

\newcommand{\EWCTLoops}{%
  \vcenter{\hbox{%
    \begin{tikzpicture}[
      x=1cm,
      y=1cm,
      scale=\EWCTAlgebraScale
    ]

      \draw[ewctA]
        (-.43,0) circle[radius=.29];

      \draw[ewctA]
        (.43,0) circle[radius=.29];

      \node[ewctlabel] at (-.43,0) {$a$};
      \node[ewctlabel] at (.43,0) {$b$};

    \end{tikzpicture}%
  }}%
}

\begin{equation}
\begin{aligned}
  \langle ijk\mid lll\rangle
  &=
  \phantom{d_M^3}\,\EWCTCell{0}
  \\[1.4em]
  &=
  d_M^3\,\EWCTCell{1}
  \\[1.4em]
  &=
  d_M^3\,\EWCTCell{2}
  \\[1.4em]
  &=
  d_M^5\,\EWCTTheta{\min(l,i)}{\min(l,j)}{\min(l,k)}=d_M^5 d_{\A_a} d_{\A_b},
\end{aligned}
\label{eq:triangular-categorical-trace}
\end{equation}
where $a$ and $b$ are the two smallest indices among $\min(l,i),\min(l,j)$ and $\min(l,k)$. Notice that we denote the algebra $A_i$ by $i$ in the fusion diagram.

\section{Duality between kagome lattice and triangular lattice}
\label{App:kagome-to-triangle}
We briefly review the coupling relations for kagome statistical models under lattice duality \cite{Wu1976Duality}, focusing on group-difference nearest-neighbor models.

Let $L$ denote a finite planar kagome lattice and $L^\vee$ its dual lattice, which is the diced lattice in the bulk. The spin variables on $L$ take values $\mathbf{s}=(s_1,\ldots,s_m)$ in a finite Abelian group $G=\mathbb{Z}_{d_1}\times\cdots\times\mathbb{Z}_{d_m}$. On $L^\vee$, the dual spin variables are denoted by $\mathbf{h}=(h_1,\ldots,h_m)\in\widehat{G}\simeq G$. With compatible edge orientations, the partition functions are $Z_L(u)=\sum_{\{\mathbf{s}_i\}}\prod_{\langle ij\rangle\in E(L)}u(\mathbf{s}_i-\mathbf{s}_j)$ and $Z_{L^\vee}(\lambda)=\sum_{\{\mathbf{h}_i\}}\prod_{\langle ij\rangle\in E(L^\vee)}\lambda(\mathbf{h}_i-\mathbf{h}_j)$. The exact duality relation
\begin{equation}
    Z_L(u)=\left(\prod_{i=1}^{m}d_i\right)^{1-N_D}Z_{L^\vee}(\lambda),
\end{equation}
where $N_D=|V(L^\vee)|$ is the number of vertices of the dual lattice, equivalently the number of faces of $L$, including the exterior face. The original and dual Boltzmann weights are related by the discrete Fourier transformation
\begin{equation}
    \lambda(\mathbf{h})=
    \sum_{\mathbf{s}\in G}
    \exp\left(2\pi i\sum_{j=1}^{m}
    \frac{h_j s_j}{d_j}\right)u(\mathbf{s}).
\end{equation}

The next step is to sum over isolated deg-3 vertex on diced lattice and obtain the local partition function of triangle, the triangle we consider is $[123]$ and the internal deg-3 vertex is $0$.
\begin{equation}
    W(h_1,h_2,h_3) = \sum_{h_0 \in \widehat{G}} \prod_{i=1}^3\lambda(h_i-h_0)
\end{equation}

For example, consider the $Q$-state Potts model on the kagome
lattice, with $G=\mathbb{Z}_Q$ and $m=1$. Its nearest-neighbor
Boltzmann matrix is $U=\mathbf{1}\mathbf{1}^T+vI_Q$, where
$v=e^K-1$, or equivalently $u(s)=1+v\delta_{s,0}$.
Applying the Fourier transformation, we obtain
$\lambda(h)
    =\sum_{s=0}^{Q-1}e^{2\pi i hs/Q}
    (1+v\delta_{s,0}) \notag
    =Q\delta_{h,0}+v
    =v\left(1+Q/v\delta_{h,0}\right).
$
Up to an overall normalization, the dual diced model
is therefore another Potts model with coupling
$v^\vee=e^{K^\vee}-1=Q/v$. 

Summing over the deg-3 spin $h_0$, we recover the
effective triangular face weight of the form in Eq. 
\eqref{eq:generic-potts-partition-func} with
$A=Q+3Q/v, B=Q^2/v^2, C=Q^3/v^3$,
up to an overall factor $v^3$.
Equivalently, up to an overall normalization, we have
$A=v^3+3v^2, B=Qv, C=Q^2$.

More generally, for the kagome Potts model with
isotropic nearest-neighbor coupling $K_2=\ln(1+v)$
and three-body coupling $K_3$, the corresponding
coefficients are given by
$A=e^{3K_2+K_3}-3e^{K_2}+2,
B=Q(e^{K_2}-1), C=Q^2$,
up to an overall normalization \cite{Dual-relation-wu}.

For the kagome Ashkin--Teller model, we have
$G=\mathbb{Z}_2\times\mathbb{Z}_2$, with $m=2$ and
$d_1=d_2=2$. The original couplings are $J,K$, as in
Eq.~\eqref{eq:at-hamiltonian-tri}, with four edge
Boltzmann weights
$(\omega_0,\omega_1,\omega_2,\omega_3)
=(e^{2J+K},e^{-K},e^{-K},e^{-2J+K})$.
In the next step we apply fourier transformation, the diced-lattice weights
are $(\omega_0^\vee,\omega_1^\vee,
\omega_2^\vee,\omega_3^\vee)=(a,b,b,c)$, where
$a = 2(e^K\cosh(2J)+e^{-K}),
b = 2e^K\sinh(2J),
c= 2(e^K\cosh(2J)-e^{-K}).
$
The diced couplings are
$J^\vee=\frac14\ln(a/c)$ and
$K^\vee=\frac14\ln(ac/b^2)$, whenever these
couplings are real. Our result is consistent with Ref.~\cite{Huang2013hintermann}.

Summing over the internal deg-3 spin, we obtain
four possible triangular face weights, corresponding
to $(g_1,g_2,g_3)$=$(e,e,e)$, $(e,e,r)$, $(e,e,rs)$, and $(e,r,s)$,
respectively:
$W_0 = a^3+2b^3+c^3,
W_1 = b(a^2+c^2)+b^2(a+c),
W_2 = ac(a+c)+2b^3,
W_3 = b^2(a+c)+2abc.
$
We express the resulting face weight of orientation
$s\in\{+,-\}$ as
$W_s=\mathcal{N}_s
\exp(J_s A_f+K_s B_f+M_s\Delta_f)$,
where
$A_f=\sum_{\langle ij\rangle\subset f}
(\sigma_i\sigma_j+\tau_i\tau_j)$,
$B_f=\sum_{\langle ij\rangle\subset f}
\sigma_i\sigma_j\tau_i\tau_j$, and
$\Delta_f=\delta_{g_1g_2}\delta_{g_2g_3}$.
Comparing the four weights gives
\begin{equation}
J_s=\frac14\ln\frac{W_1}{W_3},\quad
K_s=\frac14\ln\frac{W_2}{W_3},\quad
M_s=\ln\frac{W_0W_3^2}{W_1^2W_2}.
\end{equation}
For uniform kagome couplings, the two orientations
have identical face weights. Since each triangular
edge is shared by one triangle of each orientation,
the effective nearest-neighbor couplings are
$\widetilde J=J_++J_-$ and
$\widetilde K=K_++K_-$,
while $M_s$ remains a three-spin face interaction.

\section{Potts/RSOS model mapping with strange correlators}
\label{App:potts_RSOS_mapping}
In this section, we explain the mapping between the Potts/RSOS models and their corresponding strange correlator formalisms on triangular, honeycomb and kagome lattice respectively. 

\subsection{Match with triangular Potts model}
\label{App:triangular-potts-mapping}
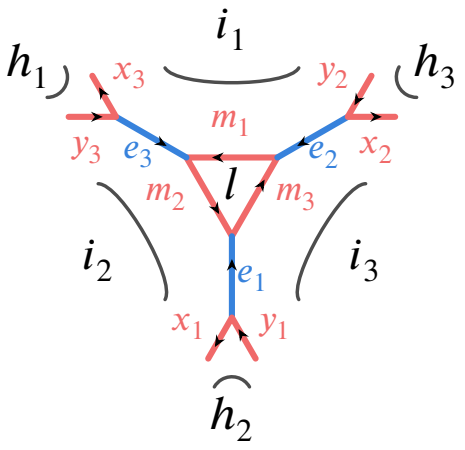
\begin{figure}[!htbp]
\centering
\begin{tikzpicture}[
  scale=0.56,
  rotate=180,
  every node/.style={font=\scriptsize,inner sep=0.8pt},
  flow/.style={
    decoration={
      markings,
      mark=at position 0.72 with {
        \arrow{Stealth[length=2.2pt,width=1.9pt]}
      }
    },
    postaction={decorate}
  },
  guide/.style={
    draw=black!70,
    line width=0.65pt,
    line cap=round
  }
]

\def\Rcentral{0.62}
\def\Lblue{0.96}
\def\Lfork{0.56}
\def\Rlabel{2.52}

\pgfmathsetmacro{\Router}{\Rcentral+\Lblue}
\pgfmathsetmacro{\Rmid}{\Rcentral+0.52*\Lblue}

\foreach \j/\ang in {1/90,2/210,3/330}{
  \coordinate (c\j) at (\ang:\Rcentral);
  \coordinate (o\j) at (\ang:\Router);
}

\draw[module] (c2)--(c3)--(c1)--cycle;
\node[font=\small] at (0,0) {$l$};

\path[flow] (c2)--(c3);
\path[flow] (c3)--(c1);
\path[flow] (c1)--(c2);

\node[modulelabel,above=3pt]
  at ($(c2)!0.5!(c3)$) {$m_1$};
\node[modulelabel,left=3pt]
  at ($(c3)!0.5!(c1)$) {$m_2$};
\node[modulelabel,right=3pt]
  at ($(c1)!0.5!(c2)$) {$m_3$};

\foreach \j/\ang/\normal/\labelj in {
  1/90/180/2,
  2/210/120/3,
  3/330/60/1
}{
  \path (o\j) ++({\ang-30}:\Lfork)
    coordinate (x\j);
  \path (o\j) ++({\ang+30}:\Lfork)
    coordinate (y\j);

  \draw[algebra] (o\j)--(c\j);

  \path[flow] (o\j)--(c\j);

  \draw[module] (x\j)--(o\j)--(y\j);

  \path[flow] (o\j)--(x\j);
  \path[flow] (y\j)--(o\j);

  \path (\ang:\Rmid) ++(\normal:0.25)
    node[channel] {$e_{\j}$};

  \path (o\j)
    ++({\ang-30}:0.34)
    ++({\ang-120}:0.39)
    node[modulelabel] {$x_{\j}$};

  \path (o\j)
    ++({\ang+30}:0.34)
    ++({\ang+120}:0.39)
    node[modulelabel] {$y_{\j}$};

  \node[font=\small]
    at (\ang:{\Rlabel+0.26}) {$h_{\labelj}$};

  \begin{scope}[
    shift={(\ang:\Rlabel)},
    rotate={\ang-90}
  ]
    \draw[guide] (210:0.24)
      arc[start angle=210,end angle=330,radius=0.24];
  \end{scope}
}

\foreach \ang/\lab in {
  150/i_3,
  270/i_1,
  30/i_2
}{
  \draw[guide]
    ({\ang-30}:1.58)
    .. controls
      ({\ang-30}:1.31)
      and ({\ang+30}:1.31)
    .. ({\ang+30}:1.58);

  \node[font=\small]
    at (\ang:1.82) {$\lab$};
}

\end{tikzpicture}
\caption{
Oriented local block of the strange correlator for Potts and RSOS model.
}
\label{fig:oriented-sc-block}
\end{figure}

To match with local partition function in generic triangular Potts model Eq. \eqref{eq:generic-potts-partition-func}, we consider the competing algebras $\A_0 = 0$ and $\A_1 =\bigoplus_{g=0}^{Q-1} g$ with common module $M=\bigoplus_{g=0}^{Q-1} g$ in $\mathrm{Vec}_{\mathbb{Z}_Q}$, with anisotropic couplings $\A_0+r_i \A_1, (i=1,2,3)$ and corresponding three-body interaction $\phi_{ijk}$. The local block is shown in Fig.~\ref{fig:oriented-sc-block}.

The six $6j$-symbols in the partition function are
\begin{equation}
\begin{aligned}
\mathcal{T}=&\sixj{m_2}{e_3^*}{m_1}{i_1}{l}{i_2}
\sixj{m_3}{e_1^*}{m_2}{i_2}{l}{i_3}
\sixj{m_1}{e_2^*}{m_3}{i_3}{l}{i_1}\\
&\qquad\times
\sixj{x_1}{e_1}{y_1}{i_3}{h_2}{i_2}
\sixj{x_2}{e_2}{y_2}{i_1}{h_3}{i_3}
\sixj{x_3}{e_3}{y_3}{i_2}{h_1}{i_1},
\end{aligned}
\end{equation}
where the 6j-symbol is$
\sixj{a}{b}{c}{i}{j}{k}=\delta_{a,j-k} \delta_{b,k-i} \delta_{c,j-i}
$. This gives constraints $m_a=l-i_a, x_a = h_{a+1}-i_{a+1}, y_a=h_{a+1}-i_{a+2}, e_a=i_{a+1}-i_{a+2}$, here the plus is understood in the sense that $a = (a \; \mathrm{mod} \; 3) +1$. Hence the tensor value can be determined once $i_1,i_2,i_3$ and $l,h_1,h_2,h_3$ are set.   

The local tensor from the strange correlator decomposes into different algebra configurations as in Eq.~\eqref{eq:equal distance}. Since the model parameters are placed on edges $e_1,e_2,e_3$, the partition function depends only on $i_1,i_2,i_3$, whilst the summation of $l,h_1,h_2,h_3$ can be taken as an overall constant. The value of the local tensor depends only on $\delta_{i_1,i_2}$, $\delta_{i_1,i_3}$ and $\delta_{i_2,i_3}$. Eq.~\eqref{eq:potts mapping} then gives the exact match with the local weight Eq.~\eqref{eq:generic-potts-partition-func} of the triangular Potts model.

\subsection{Mapping for the generic triangular RSOS model}
\label{app:triangular-rsos-mapping}
We clarify the model mapping for the generic partition function of the RSOS model with three-body interactions. We start from the generic Potts model and transform it into a loop model through the FK representation~\cite{Jacobsen_2012_Pott_RSOS_kagome}. When $Q=4\cos^2(\pi/p)$, it admits an RSOS representation \cite{Richard_2005_RSOS_Potts}, corresponding to the $A_{p-1}$ height model. We can therefore obtain a translated form of the partition function that can be matched with the strange correlator. Finally, we write down the strange correlator using the same block as in the main text, evaluate it, and give the exact dictionary. 

The local partition function of the $Q$-Potts model is
\begin{equation}
    W_P(\sigma_1,\sigma_2,\sigma_3)
    =
    A+B_1\delta_{12}+B_2\delta_{23}
    +B_3\delta_{31}+C\delta_{12}\delta_{23}
\end{equation}
where each vertex carries a spin
$\sigma_i\in\{1,2,\ldots,Q\}$, and
$\delta_{ij}\coloneqq\delta_{\sigma_i,\sigma_j}$. These terms can be understood in terms of the connectivity of the three points $1,2,3$. If two adjacent spins are connected by an edge, they are constrained to be identical and belong to the same cluster; the choices of connectivity then correspond exactly to the terms. We use $|$ to denote the separation between clusters. The cluster patterns are \begin{equation}
    P=\{1|2|3,\;12|3,\;23|1,\;31|2,\;123\}.
\end{equation}
These patterns correspond to the terms in the partition function. The coefficient of each choice $p\in P$ is $c_p$. Thus, we have
\begin{equation}
\begin{aligned}
    &c_{1|2|3}=A,\\
    &c_{12|3}=B_1,
    c_{23|1}=B_2,
    c_{31|2}=B_3,\\
    &c_{123}=C.
\end{aligned}
\end{equation}

Globally, the partition
function is obtained by summing over all spin configurations,
\begin{equation}
    Z_P
    =
    \sum_{\{\sigma_v\}}
    \prod_{\triangle}
    W_P(\sigma_{\triangle,1},
        \sigma_{\triangle,2},
        \sigma_{\triangle,3}).
\end{equation}
Here, the product runs over triangles of the same orientation. It can be rewritten as a sum over choices of local configurations $p\in P$: \begin{equation}
    Z_P
    =
    \sum_{\mathcal{C}}
    Q^{k(\mathcal{C})}
    \prod_{p\in P}
    (c_p)^{N_p(\mathcal{C})}
\end{equation}
We can further rewrite it in the form of a loop model\cite{Richard_2005_RSOS_Potts, Jacobsen_2017_RSOS}:
\begin{equation}
    Z_{\mathrm{loop}}=n^{|V|} \sum_{\mathcal{C}} n^{l(\mathcal{C})} \prod_{p \in P} (a_p)^{N_p(\mathcal{C})}
    \end{equation}
    where $n=\sqrt{Q}$ is the weight of a loop. The relations between $a$ and $c$ are
    \begin{equation}
    \begin{aligned}
        &a_{1|2|3} = c_{1|2|3}, \\&a_{12|3}=\frac{c_{12|3}}{n},
a_{23|1}=\frac{c_{23|1}}{n}, a_{31|2}=\frac{c_{31|2}}{n},\\
&a_{123}=\frac{c_{123}}{n^2}
\end{aligned}
    \end{equation}

When $Q = 4\cos^{2}(\pi/p), p=3,4,\cdots$, the loop model admits an RSOS
representation \cite{Richard_2005_RSOS_Potts}, corresponding to the
$A_{p-1}$ height model. We place height variables on the vertices of
both the original lattice and its dual lattice. The allowed heights are
$h\in\{1,2,\cdots,p-1\}$. Every pair of adjacent vertices has one original vertex $h$ and one dual vertex $h'$. Their heights satisfy $|h-h'|=1$. For convenience, we define $A_{hh'}=\delta_{|h-h'|,1}$. The weight associated with a height $h$ is 
\begin{equation}
    S_h = \frac{\sin (h\pi /p)}{\sin (\pi/p)}
\end{equation} 

The identical expressions give a direct dictionary between the $A_{p-1}$ and $A_{k+1}$ notations, as listed in Table~
\ref{tab:notation-dictionary} below.

\begin{table}[!h]
    \centering
    \caption{Dictionary between the $A_{p-1}$ and $A_{k+1}$ notations.}
    \begin{tabular}{c|c}
        \hline
        $A_{p-1}$ notation & Our $A_{k+1}$ notation \\
        \hline
        $p$ & $k+2$ \\
        $A_{p-1}$ & $A_{k+1}$ \\
        $h=1,\ldots,p-1$ & $a=0,\ldots,k$ \\
        $h$ & $a+1$ \\
        $S_h = \frac{\sin (h\pi /p)}{\sin (\pi/p)}$ & $d_a=\frac{\sin \left((a+1)\pi /(k+2)\right)}{\sin (\pi/(k+2))}$ \\
        $\sqrt{Q}=2\cos(\pi/p)$ & $d_1$ \\
        \hline
    \end{tabular}
    \label{tab:notation-dictionary}
\end{table}

In the following, we label the heights by the corresponding simple objects $0,1,\ldots,k$ and denote their quantum dimensions by $d_a$. The weights contributed by particular choices of connections between the heights $h,l,a,b$ are represented by the following terms \cite{Richard_2005_RSOS_Potts}:
\begin{equation}
\begin{aligned}
   &I_{ab;hl} \coloneqq \IDiagram[0.8] = \delta_{hl} A_{ah}A_{bh}, \\
    &E_{ab;hl}\coloneqq \EDiagram[0.8] = \delta_{ab}A_{ah}A_{al}
    \frac{\sqrt{d_h d_l}}{d_a}.
\end{aligned}
\end{equation}
Here, $E$ is the generator of the Temperley--Lieb algebra. Its algebraic relations ensure that each loop contributes a factor of $n$\cite{abramsky2009temperleyliebalgebraknottheory, Richard_2005_RSOS_Potts}. 

\begin{figure}[!h]
\centering

\begin{tikzpicture}[scale=0.6]

\def\Rtri{1.55}   %
\def\Rp{1.9}     %
\def\Rh{1.7}     %

\coordinate (i1) at (90:\Rtri);
\coordinate (i2) at (210:\Rtri);
\coordinate (i3) at (330:\Rtri);

\draw[
  black,
  line width=1pt,
  line cap=round,
  line join=round
]
(i1)--(i2)--(i3)--cycle;

\node[above=3pt] at (i1) {$i_1$};
\node[below left=2pt] at (i2) {$i_2$};
\node[below right=2pt] at (i3) {$i_3$};

\node at (150:\Rh) {$h_1$};

\node at (270:\Rh) {$h_2$};

\node at (30:\Rh) {$h_3$};

\coordinate (p1) at (120:\Rp);
\coordinate (p2) at (180:\Rp);
\coordinate (p3) at (240:\Rp);
\coordinate (p4) at (300:\Rp);
\coordinate (p5) at (0:\Rp);
\coordinate (p6) at (60:\Rp);
\coordinate (l) at (0:0);

\foreach \p in {p1,p2,p3,p4,p5,p6}{
  \fill (\p) circle (2.2pt);
}

\node[above left=2pt] at (p1) {$p_1$};
\node[left=4pt] at (p2) {$p_2$};
\node[below left=2pt] at (p3) {$p_3$};
\node[below right=2pt] at (p4) {$p_4$};
\node[right=4pt] at (p5) {$p_5$};
\node[above right=2pt] at (p6) {$p_6$};
\node[] at (l) {$l$};

\end{tikzpicture}

\caption{
A triangular configuration with vertex labels
$i_1,i_2,i_3$, edge labels $h_1,h_2,h_3$,
and points $p_1,\ldots,p_6$ on the TL diagram.
}
\label{fig:triangle-with-surrounding-points}

\end{figure}
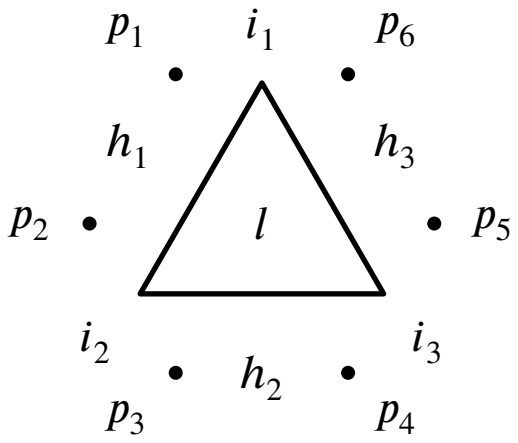

The next step is to calculate the local transfer matrix of the RSOS model using these basis elements. In Fig.~\ref{fig:triangle-with-surrounding-points}, we have heights $i_1,i_2,i_3$ and dual heights $h_1,h_2,h_3$. There are different ways to connect $\{p\}$, and each can be expressed in terms of the basis elements. 

We will identify them one by one, strictly following the method for obtaining the partition function in Ref.~\cite{Jacobsen_2017_RSOS} by extracting the $I,E$ terms. Since we are not considering the case of purely two-body interactions here, we can ignore the overall constant.
\begin{enumerate}
    \item 1|2|3: each point is in a different cluster, so we connect $(p_1,p_6),(p_2,p_3),(p_4,p_5)$, giving the basis $\Gamma_{1|2|3}$:
    \begin{equation}
        \sum_l I_{i_2i_3;h_2l} E_{h_1l;i_2i_1} I_{i_1i_3;lh_3} = \Gamma \delta_{h_1 h_2} \delta_{h_2h_3} \frac{\sqrt{d_{i_1}d_{i_2}}}{d_{h_1}}
    \end{equation}
    \item 12|3: the vertices $\{12\}$ are in the same cluster, so we connect $(p_1,p_2),(p_3,p_6),(p_4,p_5)$, giving the basis $\Gamma_{12|3}$:
    \begin{equation}
        \sum_l I_{i_2i_3;h_2l} I_{h_1l;i_2i_1} I_{i_1i_3;lh_3} = \Gamma \delta_{i_1 i_2}\delta_{h_2h_3}
    \end{equation}
    \item 23|1: the vertices $\{23\}$ are in the same cluster, so we connect $(p_1,p_6),(p_2,p_5),(p_3,p_4)$, giving the basis $\Gamma_{23|1}$:
\begin{equation}
        \sum_l E_{i_2i_3;h_2l} E_{h_1l;i_2i_1} I_{i_1i_3;lh_3} = \Gamma \delta_{i_2i_3}\delta_{h_1h_3}\sqrt{\frac{d_{i_1}d_{h_2}}{d_{i_2}d_{h_1}}}
    \end{equation}

    \item 31|2: the vertices $\{31\}$ are in the same cluster, so we connect $(p_1,p_4),(p_2,p_3),(p_5,p_6)$, giving the basis $\Gamma_{31|2}$:
    \begin{equation}
        \sum_l I_{i_2i_3;h_2l} E_{h_1l;i_2i_1} E_{i_1i_3;lh_3} = \Gamma  \delta_{i_1i_3}\delta_{h_1h_2}\sqrt{\frac{d_{i_2}d_{h_3}}{d_{i_1}d_{h_1}}}
    \end{equation}
    \item 123: all vertices are in the same cluster, so we connect $(p_1,p_2),(p_3,p_4), (p_5,p_6)$. There are four ways to connect them: $(12,13),(12,23),(13,23),(12,13,23)$. These cases differ in whether each line encircles the internal $l$: the first three do, whereas the last does not and generates an extra loop around $l$. The connectivities are the same, and we calculate each term to obtain the basis $\Gamma_{123}$:

    (12,13)
    \begin{equation}
        \sum_l I_{i_2i_3;h_2l} I_{h_1l;i_2i_1} E_{i_1i_3;lh_3} = \Gamma \delta_{i_1 i_2} \delta_{i_2 i_3} \frac{\sqrt{d_{h_2} d_{h_3}}}{d_{i_1}}
    \end{equation}
    (12,23)
    \begin{equation}
        \sum_l E_{i_2i_3;h_2l} I_{h_1l;i_2i_1} I_{i_1i_3;lh_3} = \Gamma \delta_{i_1 i_2} \delta_{i_2 i_3} \frac{\sqrt{d_{h_2} d_{h_3}}}{d_{i_1}}
    \end{equation}
    (13,23)
    \begin{equation}
        \sum_l E_{i_2i_3;h_2l} E_{h_1l;i_2i_1} E_{i_1i_3;lh_3} = \Gamma \delta_{i_1 i_2} \delta_{i_2 i_3} \frac{\sqrt{d_{h_2} d_{h_3}}}{d_{i_1}}
    \end{equation}
    (12,13,23):
    \begin{equation}
        \frac{1}{n}\sum_l E_{i_2i_3;h_2l} I_{h_1l;i_2i_1} E_{i_1i_3;lh_3} = \Gamma \delta_{i_1 i_2} \delta_{i_2 i_3} \frac{\sqrt{d_{h_2} d_{h_3}}}{d_{i_1}}
    \end{equation}

    Importantly, the (12,13,23) case should be divided by $n$ because we generate an extra bubble around $l$. All four terms above give the same basis form.  
    
\end{enumerate}
Here, $\Gamma \coloneqq A_{i_1 h_1} A_{i_2 h_1} A_{i_2 h_2} A_{i_3 h_2}A_{i_3 h_3} A_{i_1 h_3}$ is the constraint on the heights. Overall, the partition function we want to match is
\begin{equation}
    W_{\mathrm{RSOS}} = A \Gamma_{1|2|3} + \frac{B_1}{n} \Gamma_{12|3} + \frac{B_2}{n}\Gamma_{23|1} + \frac{B_3}{n}\Gamma_{31|2}+ \frac{C}{n^2 }\Gamma_{123}\label{RSOS_local_weights}
\end{equation}

Next, we will show how to recover Eq.~\eqref{RSOS_local_weights} from the strange correlator. We consider the following block:
\begin{figure}[!h]
\centering
\begin{tikzpicture}[
  scale=0.90,
  rotate=180,
  every node/.style={font=\small,inner sep=1.5pt},
  algebra/.style={
    draw=AlgBlue,line width=1.15pt,
    line cap=round,line join=round
  },
  module/.style={
    draw=ModRed,line width=1.15pt,
    line cap=round,line join=round
  },
  guide/.style={
    draw=black,line width=0.65pt,line cap=round
  }
]
  \definecolor{AlgBlue}{RGB}{55,130,220}
  \definecolor{ModRed}{RGB}{240,105,105}

  \def\Rcentral{0.55}
  \def\Lblue{0.72}
  \def\Lfork{0.56}
  \def\Rlabel{1.96}
  \pgfmathsetmacro{\Router}{\Rcentral+\Lblue}
  \pgfmathsetmacro{\Rmid}{\Rcentral+\Lblue/2}

  \foreach \j/\ang in {1/90,2/210,3/330}{
    \coordinate (c\j) at (\ang:\Rcentral);
    \coordinate (o\j) at (\ang:\Router);
  }
  \draw[module] (c1)--(c2)--(c3)--cycle;

  \node[inner sep=0pt] at (90:0) {$l$};

  \foreach \j/\ang/\normal/\labelj in {
    1/90/180/2,
    2/210/120/3,
    3/330/60/1
  }{
    \draw[algebra] (c\j)--(o\j);

    \path (\ang:\Rmid) ++(\normal:0.23)
      node[text=AlgBlue] {$e_{\j}$};

    \draw[module]
      (o\j) ++({\ang-30}:\Lfork)
      -- (o\j)
      -- ++({\ang+30}:\Lfork);

    \node at (\ang:\Rlabel) {$h_{\labelj}$};

    \begin{scope}[
      shift={(\ang:\Rlabel)},
      rotate={\ang-90}
    ]
      \draw[guide] (210:0.24)
        arc[start angle=210,end angle=330,radius=0.24];
    \end{scope}
  }

  \foreach \ang/\lab in {150/i_3,270/i_1,30/i_2}{
    \draw[guide]
      ({\ang-30}:1.52)
      .. controls ({\ang-30}:1.22)
               and ({\ang+30}:1.22)
      .. ({\ang+30}:1.52);

    \node at (\ang:1.60) {$\lab$};
  }
\end{tikzpicture}
\caption{Local block of the strange correlator.}
\end{figure}
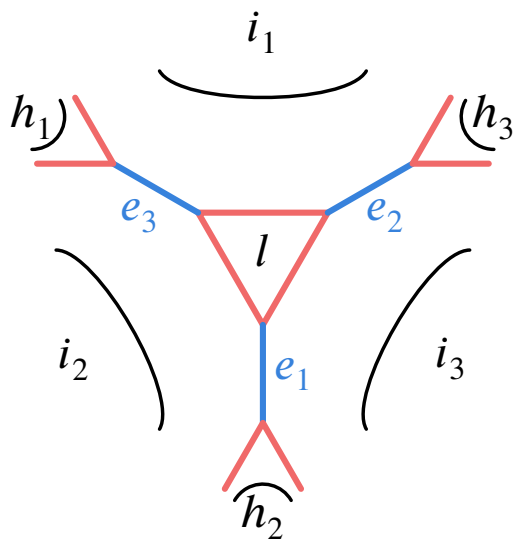

To obtain the three-body term, we again add a factor $\phi_{\alpha_1\alpha_2\alpha_3}$ for the three attached algebras $(\A_{\alpha_1}, \A_{\alpha_2}, \A_{\alpha_3})$ and set $\phi_{000}=1$. The explicit expression for the strange correlator is
\begin{equation}
\begin{aligned}
    W_{\mathrm{SC}} = \sum_{l} \sum_{\alpha_1 \alpha_2 \alpha_3 \in \{0,1\}} \sum_{e_j\in \A_{\alpha_j}} &\phi_{\alpha_1\alpha_2\alpha_3} r_1^{\alpha_1} r_2^{\alpha_2} r_3^{\alpha_3} d_l d_{e_1} d_{e_2 }d_{e_3 } \\
    &\times \sixj{1}{e_1}{1}{i_3}{h_2}{i_2} \sixj{1}{e_2}{1}{i_1}{h_3}{i_3} \sixj{1}{e_3}{1}{i_2}{h_1}{i_1} \\&\times \sixj{1}{e_1}{1}{i_2}{l}{i_3} \sixj{1}{e_2}{1}{i_3}{l}{i_1} \sixj{1}{e_3}{1}{i_1}{l}{i_2}
\end{aligned}
\end{equation}
where we have taken the module function into account by absorbing it into $\sqrt{d_{e_1} d_{e_2} d_{e_3}}$. Together with the convention of the string-net model, this gives the factor $d_{e_1} d_{e_2} d_{e_3}$. We have not included the quantum dimensions of the vertices; we discuss them below.

The expression is understood up to an overall normalization factor.
Here we keep the external heights $i_a,h_a$ fixed and
sum over the internal labels $l,e_a$ and algebra choices
$\alpha_a\in\{0,1\}$.

By evaluating the $6j$ symbols, we find $B W_{\mathrm{SC}} = W_{\mathrm{RSOS}}$, where the local factor is
$B=\sqrt{d_{i_1}d_{i_2}d_{h_2}d_{h_3}}.$ Although $ B$ depends on the external heights, when we concatenate all blocks on a periodic lattice, each external height appears twice inside the square
roots, so that $
\prod_{\triangle} B
=\prod_v d_{i_v}\prod_{v^*}d_{h_{v^*}}.
$ These factors are exactly the vertex quantum dimensions
we omitted temporarily in the string-net state sum, so the global partition function is matched. Therefore, this normalization
does not affect the partition function, and we obtain
the following dictionary.
\begin{equation}
\begin{split}
&A = \phi_{111}r_1r_2r_3\\
&B_1 = \phi_{110}r_1r_2, B_2 = \phi_{011}r_2r_3, B_3 = \phi_{101}r_1r_3\\
&C = 1 + \phi_{100}r_1 + \phi_{010}r_2 + \phi_{001}r_3, 
\label{eq:rsos-mapping}
\end{split}    
\end{equation}

\subsection{Generalized KW duality between triangular and honeycomb lattices via F-move}

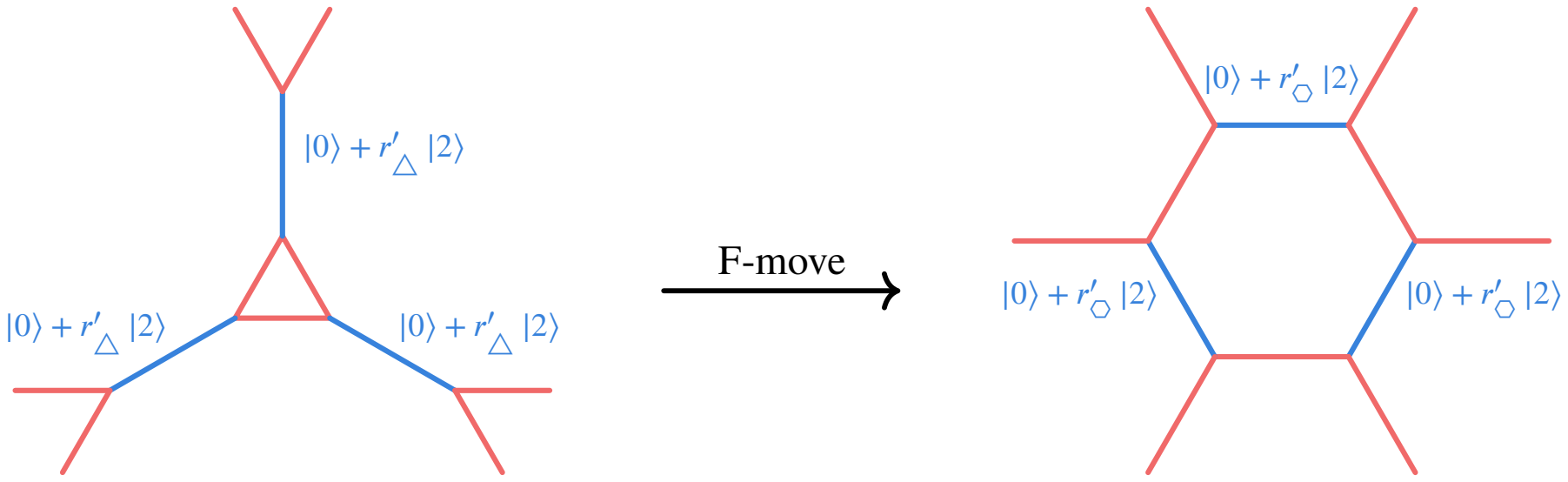
\begin{figure}[!h]
\centering

\begin{tikzpicture}[scale=1]

\def\redlen{0.72}

\def\blen{1.10}

\def\extred{0.72}

\def\leftscale{1.0}

\pgfmathsetmacro{\Rtri}{\redlen/sqrt(3)}

\def\Rhex{\redlen}

\pgfmathsetmacro{\yLtop}{
  \leftscale*(\Rtri + \blen + \extred*sin(60))
}

\pgfmathsetmacro{\yLbot}{
  \leftscale*(-0.5*\Rtri - 0.5*\blen - \extred*sin(60))
}

\pgfmathsetmacro{\yRtopRaw}{
  sqrt(3)*\Rhex/2 + \extred*sin(60)
}

\pgfmathsetmacro{\rightscale}{
  (\yLtop - \yLbot)/(2*\yRtopRaw)
}

\pgfmathsetmacro{\Ryshift}{
  (\yLtop + \yLbot)/2
}

\begin{scope}[shift={(-3.8,0)},scale=\leftscale]

  \coordinate (LC) at (0,0);

  \coordinate (Lt) at (0,\Rtri);

  \pgfmathsetmacro{\Llx}{-\Rtri*cos(30)}
  \pgfmathsetmacro{\Lly}{-\Rtri*sin(30)}
  \pgfmathsetmacro{\Lrx}{ \Rtri*cos(30)}
  \pgfmathsetmacro{\Lry}{-\Rtri*sin(30)}

  \coordinate (Ll) at (\Llx,\Lly);
  \coordinate (Lr) at (\Lrx,\Lry);

  \draw[module]
    (Lt)--(Ll)--(Lr)--cycle;

  \coordinate (Ltop) at (0,{ \Rtri+\blen });

  \coordinate (Lbl) at
    ({\Llx-\blen*cos(30)},
     {\Lly-\blen*sin(30)});

  \coordinate (Lbr) at
    ({\Lrx+\blen*cos(30)},
     {\Lry-\blen*sin(30)});

  \draw[algebra]
    (Lt)--(Ltop)
    node[channel,pos=0.57,right=3pt,scale=1.0]
    {$\ket{0}+r'_\triangle\ket{2}$};

  \draw[algebra]
    (Ll)--(Lbl)
    node[channel,pos=0.53,above left=-1pt,scale=1.0]
    {$\ket{0}+r'_\triangle\ket{2}$};

  \draw[algebra]
    (Lr)--(Lbr)
    node[channel,pos=0.53,above right=-1pt,scale=1.0]
    {$\ket{0}+r'_\triangle\ket{2}$};

  \draw[module] (Ltop)--++(60:\extred);
  \draw[module] (Ltop)--++(120:\extred);

  \draw[module] (Lbl)--++(180:\extred);
  \draw[module] (Lbl)--++(240:\extred);

  \draw[module] (Lbr)--++(0:\extred);
  \draw[module] (Lbr)--++(300:\extred);

\end{scope}

\draw[
  ->,
  black,
  line width=1.1pt,
  line cap=round
]
  (-0.9,0)--(0.9,0) node[above, pos=0.5]  {F-move};

\begin{scope}[shift={(3.8,\Ryshift)},scale=\rightscale]

  \coordinate (H1) at ({-\Rhex/2},{ sqrt(3)*\Rhex/2});
  \coordinate (H2) at ({ \Rhex/2},{ sqrt(3)*\Rhex/2});
  \coordinate (H3) at ({ \Rhex},0);
  \coordinate (H4) at ({ \Rhex/2},{-sqrt(3)*\Rhex/2});
  \coordinate (H5) at ({-\Rhex/2},{-sqrt(3)*\Rhex/2});
  \coordinate (H6) at ({-\Rhex},0);

  \draw[algebra] (H1)--(H2);

  \draw[module] (H2)--(H3);

  \draw[algebra] (H3)--(H4);

  \draw[module] (H4)--(H5);

  \draw[algebra] (H5)--(H6);

  \draw[module] (H6)--(H1);

  \draw[module] (H1)--++(120:\extred);
  \draw[module] (H2)--++(60:\extred);
  \draw[module] (H3)--++(0:\extred);
  \draw[module] (H4)--++(300:\extred);
  \draw[module] (H5)--++(240:\extred);
  \draw[module] (H6)--++(180:\extred);

  \node[channel,scale=1.0,above=4pt]
    at (0,{sqrt(3)*\Rhex/2})
    {$\ket{0}+r'_\hexagon\ket{2}$};

  \node[channel,scale=1.0,left=4pt]
    at ({-3*\Rhex/4},{-sqrt(3)*\Rhex/4})
    {$\ket{0}+r'_\hexagon\ket{2}$};

  \node[channel,scale=1.0,right=4pt]
    at ({3*\Rhex/4},{-sqrt(3)*\Rhex/4})
    {$\ket{0}+r'_\hexagon\ket{2}$};

\end{scope}

\end{tikzpicture}

\caption{
Local F-moves from the triangular configuration with
$\ket{0}+r'_\triangle\ket{2}$ algebra channels to the hexagonal configuration
with $\ket{0}+r'_\hexagon\ket{2}$ algebra channels for the RSOS model.
}
\label{fig:rsos-triangle-to-hexagon-transformation}

\end{figure}

We explain in detail the generalized KW duality relating critical points on triangular and honeycomb lattices. Here we use the RSOS model in $A_{k+1} $ as an example. We put the algebra combination $|0\rangle+r'_\Delta|2\rangle$ on the triangular lattice and $|0\rangle + r'_\hexagon |2 \rangle$ on the honeycomb lattice. As illustrated in Fig.~\ref{fig:rsos-triangle-to-hexagon-transformation}, the local tensor of the competing condensate on the triangle-honeycomb lattice can be F-moved to that of the honeycomb-triangle lattice.  

The explicit transformations are
\begin{align}
\HKet{0}
\longmapsto
\frac{1}{d_1}\VKet{0}
+
\frac{\sqrt{d_2}}{d_1}\VKet{2},\\
\HKet{2}
\longmapsto
\frac{\sqrt{d_2}}{d_1}\VKet{0}
-
\frac{1}{d_1}\VKet{2},
\end{align}
where $d_i$ is the quantum dimension of object $i$ in $A_{k+1}$. Applying the transformations, we obtain
\begin{equation}
    r'_\hexagon = \frac{\sqrt{d_2}-r'_\Delta}{1+r'_\Delta\sqrt{d_2}}
\end{equation}

Translating to the algebra basis $\A_0 + r \A_1$, where $\A_0 = 0$ and $\A_1 = 0\oplus2$, through $r'_{\Delta/\hexagon} = \sqrt{d_2} r_{\Delta/\hexagon}/ (1 + r_{\Delta/\hexagon})$, we have
\begin{equation}
   r_\Delta r_\hexagon = d_{\A_0}/d_{\A_1}
\end{equation}
which is exactly the expected duality equation.

\subsection{Mapping for the hexagonal Potts/RSOS model}

For simplicity, we consider only the two-body interaction here, as in the main text. This is a special case covered by the discussion above, since the local block $\AModuleBlock{\A}{M_{\A}}$ constitutes one-third of our original block. The result is the same: when we attach $\A_0 + r\A_1$, the mapping is
\begin{equation}
    v_\hexagon = \frac{1}{r_{\hexagon}}
\end{equation}

\subsection{Potts/RSOS model on kagome lattice}
\label{app:kagome-potts-rsos-mapping}

The match between statistical weight and strange correlator for kagome Potts/RSOS is introduced in Appendix~\ref{App:kagome-to-triangle}. Following the lattice-duality map introduced there, we consider the effective triangular face weights obtained after summing over the degree-three spins on the dual diced lattice. For each orientation $s\in\{\Delta,\nabla\}$, write $W_s=A_s+B_s(\delta_{12}+\delta_{23}+\delta_{31})+C_s\delta_{12}\delta_{23}$, where $\delta_{ij}=\delta_{h_i,h_j}$ for the remaining dual spins $h_i$. Throughout this subsection, $A_s,B_s,C_s$ denote these effective face coefficients. From the equal-distance condition, we will derive the following equation to determine the critical point:
\begin{equation}
\begin{split}
&(A_\Delta+3B_\Delta+C_\Delta)(A_\nabla+3B_\nabla+C_\nabla)\\
&\quad
-3(A_\Delta+B_\Delta)(A_\nabla+B_\nabla)+(2-Q)A_\Delta A_\nabla
=0
\end{split}
\label{eq:app-kagome-potts}
\end{equation}

For each orientation $s\in\{\Delta,\nabla\}$, the upward and downward triangles carry separate parameters $r_s$ and interaction factors $\phi_s$. We use $Q=d_{\A_1}/d_{\A_0}>1$. This applies whether we use the Potts or RSOS mapping, since both mappings for each orientation were established above for the triangular case. In the equal-distance block, each of the six algebra legs carries its own label, and the interaction factors are taken into account before contracting the module bubbles. Contracting each bubble contributes $d_M$ and gives the meet-algebra rule $\A_i \wedge \A_j = \A_{\min(i,j)}$ for our subalgebra case.

For $\mathbf j_s=(j_{1s},j_{2s},j_{3s})\in\{0,1\}^3$, define $|\mathbf j_s|=j_{1s}+j_{2s}+j_{3s}$ and
\begin{equation}
\phi_s(\mathbf j_s)=
\begin{cases}
1,&|\mathbf j_s|=0,\\
a_s,&|\mathbf j_s|=1,\\
b_s,&|\mathbf j_s|=2,\\
c_s,&|\mathbf j_s|=3.
\end{cases}
\label{eq:kagome-interaction-definitions}
\end{equation}
This specifies the three-body interaction for each orientation $s$.
\begin{center}
\begin{minipage}{\linewidth}
\centering
\resizebox{\linewidth}{!}{%
\begin{tikzpicture}[
  every node/.style={inner sep=1.5pt},
  meetlabel/.style={font=\footnotesize,text=AlgBlue,inner sep=0.8pt}
]
  \def\MeetTriR{0.30}
  \def\MeetLegR{1.12}
  \def\MeetForkL{0.35}
  \def\MeetBare#1#2#3{%
    \draw[module] (90:\MeetTriR)--(210:\MeetTriR)
      --(330:\MeetTriR)--cycle;
    \draw[algebra] (90:\MeetTriR)--(90:\MeetLegR)
      node[meetlabel,pos=0.5,right=0pt] {$#1$};
    \draw[algebra] (210:\MeetTriR)--(210:\MeetLegR)
      node[meetlabel,pos=0.5,above left=0pt] {$#2$};
    \draw[algebra] (330:\MeetTriR)--(330:\MeetLegR)
      node[meetlabel,pos=0.5,above right=0pt] {$#3$};
    \foreach \ang in {90,210,330}{
      \draw[module] (\ang:\MeetLegR)
        ++({\ang-30}:\MeetForkL)--(\ang:\MeetLegR)
        --++({\ang+30}:\MeetForkL);
    }
  }
  \def\MeetBubbles{%
      \def\MeetBlueL{0.68}
      \def\MeetBubbleR{0.17}
      \pgfmathsetmacro{\MeetNearR}{\MeetTriR+\MeetBlueL}
      \pgfmathsetmacro{\MeetCenterR}{\MeetNearR+\MeetBubbleR}
      \pgfmathsetmacro{\MeetFarR}{\MeetNearR+2*\MeetBubbleR}
      \pgfmathsetmacro{\MeetEndR}{\MeetFarR+\MeetBlueL}
      \draw[module] (90:\MeetTriR)--(210:\MeetTriR)
        --(330:\MeetTriR)--cycle;
      \foreach \ang/\labanchor in {
        90/west,210/south east,330/south west}{
        \draw[algebra] (\ang:\MeetTriR)--(\ang:\MeetNearR)
          node[meetlabel,pos=0.5,anchor=\labanchor] {$\A_0+r_{\nabla}\A_1$};
        \draw[algebra] (\ang:\MeetFarR)--(\ang:\MeetEndR)
          node[meetlabel,pos=0.5,anchor=\labanchor] {$\A_0+r_{\Delta}\A_1$};
        \draw[module] (\ang:\MeetCenterR) circle[radius=\MeetBubbleR];
        \draw[module] (\ang:\MeetEndR)
          ++({\ang-30}:\MeetForkL)--(\ang:\MeetEndR)
          --++({\ang+30}:\MeetForkL);
      }
  }

  \begin{scope}[shift={(270:1.40)}]
    \node[anchor=east,inner sep=0pt] at (180:1.25) {$\displaystyle
      |\Omega\rangle:\;\vcenter{\hbox{%
        \begin{tikzpicture}[scale=0.96]
          \MeetBubbles
        \end{tikzpicture}%
      }}$};
    \draw[->,line width=0.65pt] (180:0.95)--(0:1.15);
    \node[font={\footnotesize\linespread{1}\selectfont},align=center] at (90:0.62)
      {remove internal\\bubbles};
    \node[anchor=west,inner sep=0pt] at (0:1.25) {$\displaystyle
      |\mathbf j_{\nabla}\wedge\mathbf j_{\Delta}\rangle:\;\vcenter{\hbox{%
        \begin{tikzpicture}[scale=1.08]
          \MeetBare{\A_{\min(j_{1\nabla},j_{1\Delta})}}
            {\A_{\min(j_{2\nabla},j_{2\Delta})}}{\A_{\min(j_{3\nabla},j_{3\Delta})}}
        \end{tikzpicture}%
      }}$};
  \end{scope}
\end{tikzpicture}%
}\par

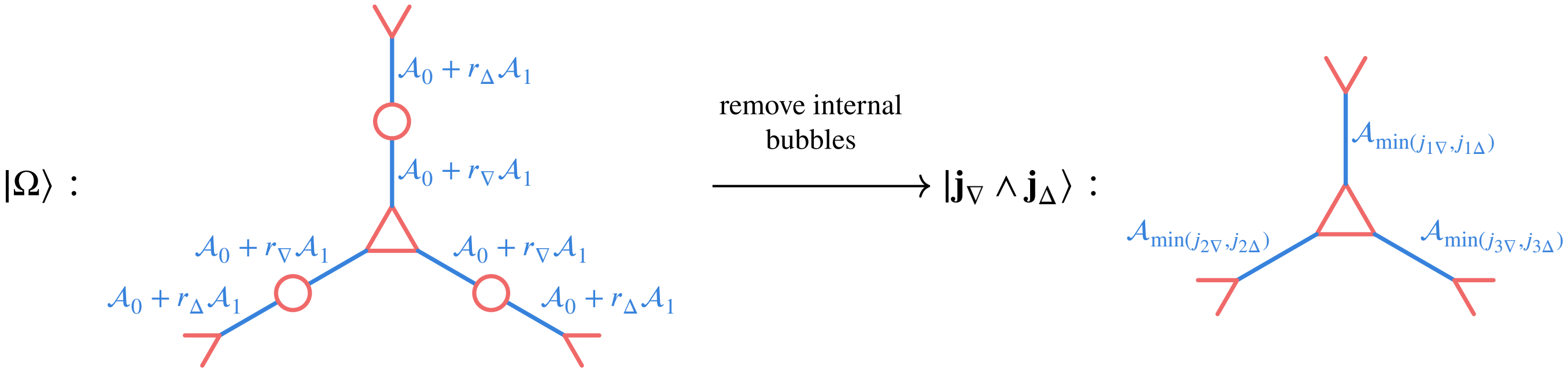
\captionof{figure}{Algebra assignments in the equal-distance block of the kagome Potts/RSOS model.
The inner and outer legs carry the $\nabla$ and $\Delta$ parameters, respectively;
the interaction factors are $\phi_\nabla$ and $\phi_\Delta$.}
\label{fig:kagome-potts-bubble-reduction}
\end{minipage}
\end{center}

The boundary condition in Fig.~\ref{fig:kagome-potts-bubble-reduction} is
\begin{equation}
\label{eq:kagome-meet-state}
|\Omega\rangle=d_M^3
\sum_{\mathbf j_{\nabla},\mathbf j_{\Delta}\in\{0,1\}^3}
r_{\nabla}^{|\mathbf j_{\nabla}|}r_{\Delta}^{|\mathbf j_{\Delta}|}
\phi_{\nabla}(\mathbf j_{\nabla})\phi_{\Delta}(\mathbf j_{\Delta})
|\mathbf j_{\nabla}\wedge\mathbf j_{\Delta}\rangle
\end{equation}
where $(\mathbf j_{\nabla}\wedge\mathbf j_{\Delta})_a=\min(j_{a\nabla},j_{a\Delta})$.
Using the interaction factors in Eq.~\eqref{eq:kagome-interaction-definitions}, we obtain
\begin{equation}
\label{eq:kagome-meet-expansion}
|\Omega\rangle=C_0|000\rangle
+C_1 |001\rangle_{\mathrm{sym}}+C_2 |011\rangle_{\mathrm{sym}}+C_3|111\rangle
\end{equation}
Here $C_1$ and $C_2$ are the coefficients of each individual state, and $|ijk\rangle_{\mathrm{sym}}$ is the sum over distinct permutations, without averaging.
For example, $|001\rangle_{\mathrm{sym}}=|001\rangle+|010\rangle+|100\rangle$,
while $|012\rangle_{\mathrm{sym}}$ contains six terms. All $C_m$ include $d_M^3$ and are given by:
\begin{equation}
\label{eq:kagome-meet-coefficients-algebra}
\begin{aligned}
C_0={}&d_M^3\bigl[
1+3a_{\nabla}r_{\nabla}+3a_{\Delta}r_{\Delta}+3b_{\nabla}r_{\nabla}^2+3b_{\Delta}r_{\Delta}^2\\
&\quad+c_{\nabla}r_{\nabla}^3+c_{\Delta}r_{\Delta}^3+6a_{\nabla}a_{\Delta}r_{\nabla}r_{\Delta}\\
&\quad+3b_{\nabla}a_{\Delta}r_{\nabla}^2r_{\Delta}+3a_{\nabla}b_{\Delta}r_{\nabla}r_{\Delta}^2\bigr],\\
C_1={}&d_M^3r_{\nabla}r_{\Delta}\bigl[
a_{\nabla}a_{\Delta}+2b_{\nabla}a_{\Delta}r_{\nabla}+2a_{\nabla}b_{\Delta}r_{\Delta}\\
&\quad+c_{\nabla}a_{\Delta}r_{\nabla}^2+a_{\nabla}c_{\Delta}r_{\Delta}^2+2b_{\nabla}b_{\Delta}r_{\nabla}r_{\Delta}\bigr],\\
C_2={}&d_M^3r_{\nabla}^2r_{\Delta}^2
\bigl[b_{\nabla}b_{\Delta}+c_{\nabla}b_{\Delta}r_{\nabla}+b_{\nabla}c_{\Delta}r_{\Delta}\bigr],\\
C_3={}&d_M^3c_{\nabla}c_{\Delta}r_{\nabla}^3r_{\Delta}^3
\end{aligned}
\end{equation}

The equal-distance condition is
\begin{equation}
\begin{aligned}
\frac{1}{d_{\A_0}}\left(C_0+3C_1+3C_2+C_3\right)
=\frac{1}{d_{\A_1}}(C_0+3C_1+3QC_2+Q^2C_3).
\end{aligned}
\end{equation}
With $d_{\A_1}=Qd_{\A_0}$, this equation reduces to
\begin{equation}
C_0+3C_1-QC_3=0.
\label{eq:kagome-potts-equal-weight}
\end{equation}

In the isotropic case of Eq.~\eqref{eq:potts mapping}, the dictionary between the partition function and the strange correlator is
\begin{equation}
A_s=c_sr_s^3,\qquad B_s=b_sr_s^2,\qquad C_s=1+3a_sr_s,
\qquad s\in\{\Delta,\nabla\}.
\label{eq:kagome-potts-effective-dictionary}
\end{equation}
Substituting this dictionary into Eq.~\eqref{eq:kagome-meet-coefficients-algebra} gives
\begin{equation}
\begin{aligned}
\frac{C_0+3C_1-QC_3}{d_M^3}={}&
(A_\Delta+3B_\Delta+C_\Delta)
(A_\nabla+3B_\nabla+C_\nabla)\\
&-3(A_\Delta+B_\Delta)(A_\nabla+B_\nabla)
+(2-Q)A_\Delta A_\nabla.
\end{aligned}
\end{equation}
Since $d_M\ne0$, the equal-distance condition~\eqref{eq:kagome-potts-equal-weight} therefore gives Eq.~\eqref{eq:app-kagome-potts}. 

For the isotropic nearest-neighbor kagome Potts model, set $(A_\Delta,B_\Delta,C_\Delta)=(A_\nabla,B_\nabla,C_\nabla)=(A,B,C)$. Appendix~\ref{App:kagome-to-triangle} gives
\begin{equation}
A=Q+\frac{3Q}{v},\qquad
B=\frac{Q^2}{v^2},\qquad
C=\frac{Q^3}{v^3},
\end{equation}
where $v=e^K-1$ and $K$ is the original kagome Potts coupling. Direct substitution into Eq.~\eqref{eq:app-kagome-potts} and division by the common factor $-Q^3/v^6$ for $v\ne0$ give Wu's conjectured critical equation~\cite{Wu_2010_kagome_1}:
\begin{equation}
v^6+6v^5+9v^4-2Qv^3-12Qv^2-6Q^2v-Q^3=0.
\label{eq:kagome-potts-wu-sextic}
\end{equation}

\section{Ashkin-Teller model mapping with strange correlators}

\subsection{Mapping for triangular Ashkin-Teller model}
\label{App:triangular-AT-mapping}
It is convenient to rewrite the partition function of the AT model on triangular lattice in edge variables~\cite{Lv_2011_AT}. The spin variables $g_i=(\sigma_i,\tau_i)$ can be denoted as group elements in $\mathbb{Z}_2\times \mathbb{Z}_2 = \{e,r,s,rs\}$. Assigning the group element $g_ig_j^{-1}$ to the edge connecting vertices $i$ and $j$, we have five types of edge values over a triangular face: $\{(e,e,e),(r,r,e),(s,s,e),(rs,rs,e),(rs,r,s)\}$. Assign weights $W_i$ to each of these five edge configurations respectively as
\begin{equation}
    W_1 = 1, W_2=W_3  = e ^{-2J-2K}, W_4=e ^{-4J}, W_5 = e ^{-4J-2K}.
    \label{eq:triangular-AT-weights}
\end{equation}
The partition function of the triangular AT model can equivalently be written as 
\begin{equation}
Z_{AT} = \sum_f\prod_{i=1}^5W_i^{|f_i|},  
\end{equation}
where we sum over all the edge configurations on each face, and $|f_i|$ is the number of type-$i$ faces in a given configuration. 

\begin{figure}[!h]
\centering

\begin{tikzpicture}[scale=0.6]

\def\s{1.20}

\pgfmathsetmacro{\Rtri}{\s/sqrt(3)}

\def\Rblue{1.85}

\coordinate (tl) at (150:\Rtri);
\coordinate (tr) at ( 30:\Rtri);
\coordinate (b)  at (270:\Rtri);

\draw[module]
  (tl)--(tr)--(b)--cycle;

\coordinate (e1) at (150:\Rblue);
\coordinate (e3) at ( 30:\Rblue);
\coordinate (e2) at (270:\Rblue);

\draw[algebra]
  (tl)--(e1)
  node[channel,pos=0.88,above left=1pt,scale=1.25]
  {$e_1$};

\draw[algebra]
  (tr)--(e3)
  node[channel,pos=0.88,above right=1pt,scale=1.25]
  {$e_3$};

\draw[algebra]
  (b)--(e2)
  node[channel,pos=0.94,below=1pt,scale=1.25]
  {$e_2$};

\node[modulelabel,above=2pt,scale=1.2]
  at (0,0.3464)
  {$2$};

\node[modulelabel,left=3pt,scale=1.2]
  at (-0.30,-0.18)
  {$2$};

\node[modulelabel,right=3pt,scale=1.2]
  at (0.30,-0.18)
  {$2$};

\node[modulelabel,scale=1.25]
  at (0,0)
  {$l$};

\foreach \ang/\lab in {
  0/1,
  120/2,
  240/3
}{
  \begin{scope}[rotate=\ang]

    \draw[
      black,
      line width=0.9pt,
      line cap=round
    ]
    (-0.88,1.30)
    arc[
      start angle=-127.6494,
      end angle=-52.3506,
      radius=1.44067
    ];

    \node[
      black,
      scale=1
    ]
      at (0,1.52)
      {$i_{\lab}$};

  \end{scope}
}

\end{tikzpicture}

\caption{
Local block of the strange correlator for Ashkin-Teller model. We divide each algebra edge apart in two sides, i.e., $x' 0+y'2 + z'4 \mapsto \sqrt{x'} 0+ \sqrt{y'} 2 + \sqrt{z'} 4$ for objects.
}
\label{fig:local-triangular-configuration}

\end{figure}
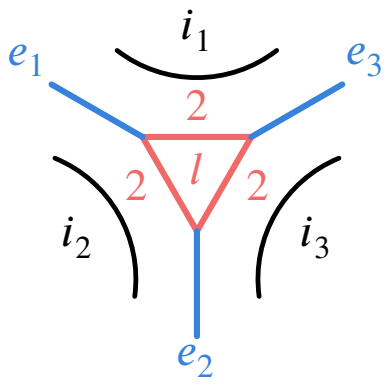

From the strange correlator side, the local block is as Fig.~\ref{fig:local-triangular-configuration}.
The local partition function is
\begin{equation}
\begin{aligned}
    W=\sum_l d_l \left(\prod_{a=1}^3 g(e_a)d_{e_a}^{1/4} \right)(x')^{N_0/2} (y')^{N_2/2}(z')^{N_4/2} \\ \times \sixj{2}{e_1}{2}{i_1 }{l}{i_2} \sixj{2}{e_2}{2}{i_2 }{l}{i_3}  \sixj{2}{e_3}{2}{i_3 }{l}{i_1}\label{sc_triangle_at}
\end{aligned}
\end{equation} where $i\in\{1,3\}$ and $N_b$ counts the algebra edges
carrying label $b\in\{0,2,4\}$ in the local block. A direct calculation shows that there are exactly five classes of non-zero W values, in one-to-one correspondence with $W_i$ above. Under the explicit mapping between statistical and categorical variables: 
\begin{equation}
    \sigma_a =(-1)^{(i_a-1)/2}, \quad \tau_a \tau_{a+1} = (-1)^{e_a/2} \sigma_a \sigma_{a+1}
\end{equation}
and the parameter mapping Eq.~\eqref{eq:match-triangular-AT}, the local strange-correlator weights reproduce
the five normalized Ashkin--Teller face weights, up to a common normalization. The local sign is removed
by choosing $g(0)=g(2)=1$ and $g(4)=-1$, which leaves
the global partition function unchanged since each
shared algebra edge contributes $g(e)^2=1$.

\subsection{Mapping and duality for honeycomb Ashkin-Teller model}
\label{app:honeycomb-at-mapping}

\subsubsection{Mapping}
We relate the hexagonal strange correlator to the couplings of the hexagonal Ashkin--Teller model.

\newcommand{\HexModuleLoop}[1][0.72]{%
  \vcenter{\hbox{%
  \begin{tikzpicture}[scale=#1,baseline={(0,0)}]

    \def\extblue{0.60}

    \coordinate (H1) at (-0.50, 0.866);
    \coordinate (H2) at ( 0.50, 0.866);
    \coordinate (H3) at ( 1.00, 0);
    \coordinate (H4) at ( 0.50,-0.866);
    \coordinate (H5) at (-0.50,-0.866);
    \coordinate (H6) at (-1.00, 0);

    \draw[module]
      (H1)--(H2)--(H3)--(H4)--(H5)--(H6)--cycle;

    \node[modulelabel,scale=1.2] at (0,0.65) {$2$};
    \node[modulelabel,scale=1.2] at (0.56,0.32) {$2$};
    \node[modulelabel,scale=1.2] at (0.56,-0.32) {$2$};
    \node[modulelabel,scale=1.2] at (0,-0.65) {$2$};
    \node[modulelabel,scale=1.2] at (-0.56,-0.32) {$2$};
    \node[modulelabel,scale=1.2] at (-0.56,0.32) {$2$};

    \node[modulelabel,scale=1.3] at (0,0) {$l$};

    \draw[algebra] (H1)--++(120:\extblue)
      node[channel,pos=0.93,above left=2pt,scale=1.15]
      {$e_1$};

    \draw[algebra] (H6)--++(180:\extblue)
      node[channel,pos=0.95,above=3pt,scale=1.15]
      {$e_2$};

    \draw[algebra] (H5)--++(240:\extblue)
      node[channel,pos=0.93,below left=2pt,scale=1.15]
      {$e_3$};

    \draw[algebra] (H4)--++(300:\extblue)
      node[channel,pos=0.93,below right=2pt,scale=1.15]
      {$e_4$};

    \draw[algebra] (H3)--++(0:\extblue)
      node[channel,pos=0.95,above=3pt,scale=1.15]
      {$e_5$};

    \draw[algebra] (H2)--++(60:\extblue)
      node[channel,pos=0.93,above right=2pt,scale=1.15]
      {$e_6$};

    \foreach \ang/\idx in {
        90/1,
        150/2,
        210/3,
        270/4,
        330/5,
        30/6
    }{
        \draw[
            black,
            line width=1.15pt,
            line cap=round
        ]
        ({\ang-18}:1.52)
        .. controls
           ({\ang-9}:1.18)
           and
           ({\ang+9}:1.18)
        ..
        ({\ang+18}:1.52);

        \node[
            text=black,
            scale=1.2
        ] at (\ang:1.98) {$i_{\idx}$};
    }

  \end{tikzpicture}}}%
}

\begin{figure}[htbp]
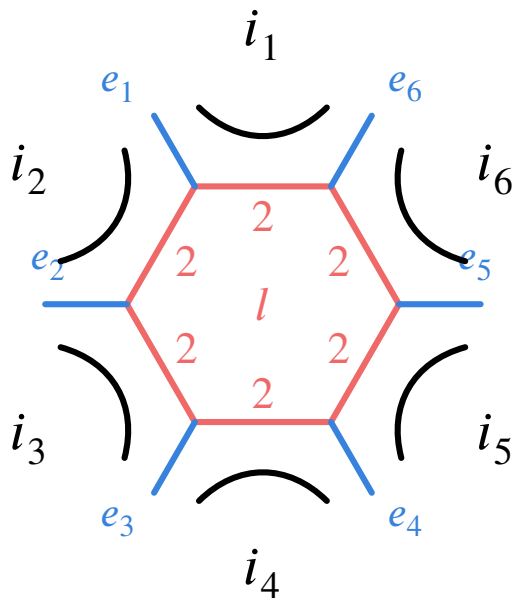

    \centering
    $\HexModuleLoop[0.9]$
    \caption{
    Local building block of the strange correlator
    for the hexagonal Ashkin--Teller model.
    The red edges carry the common module $M=2$,
    while the blue edges carry object labels
    $e_a\in\{0,2,4\}$.
    }
    \label{fig:hex-module}
\end{figure}

The strange correlator is
\begin{equation}
\begin{aligned}
    W=&\sum_l d_l \left(\prod_{a=1}^6 g(e_a) d_{e_a}^{1/4}\right) (x')^{N_0/2} (y')^{N_2/2}(z')^{N_4/2} \\ &\times \sixj{2}{e_1}{2}{i_1 }{l}{i_2} \sixj{2}{e_2}{2}{i_2 }{l}{i_3}  \sixj{2}{e_3}{2}{i_3 }{l}{i_4} \sixj{2}{e_4}{2}{i_4 }{l}{i_5} \sixj{2}{e_5}{2}{i_5 }{l}{i_6} \sixj{2}{e_6}{2}{i_6 }{l}{i_1}\label{sc_honeycomb_at}
\end{aligned}
\end{equation}

Here we have included the factor $g(e)$ mentioned in Appendix~\ref{App:triangular-AT-mapping}. The exact mapping of the spin variables remains
\begin{equation}
    \sigma_a =(-1)^{(i_a-1)/2}, \quad \tau_a \tau_{a+1} = (-1)^{e_a/2} \sigma_a \sigma_{a+1}
\end{equation}
Here the plus sign is understood in the sense of $a=(a \mod 6) + 1$.

This gives exactly the partition function $W_{g_1,g_2,g_3,g_4,g_5,g_6}$ of the hexagonal Ashkin--Teller model, with couplings between each pair $g_i, g_{i+1}$, under the original dictionary
\begin{equation}
    J = \frac{1}{4} \ln \frac{x'}{z'}, \quad K = -\frac{1}{2} \ln \frac{y'}{\sqrt{2 x'z'}}\label{eq:match-honeycomb-AT} 
\end{equation}

\subsubsection{F-move}

We use F-moves to determine the relation between the triangular and hexagonal configurations. Starting from $x_\Delta|0\rangle + y_\Delta |2\rangle + z_\Delta |4\rangle$, we seek to map it to $x_\hexagon |0\rangle + y_\hexagon |2\rangle + z_\hexagon |4\rangle$ using an F-move. The relation is given in Ref.~\cite{2D_CFT_Factory}:
\begin{align}
&\HKet{0}
\longmapsto
\frac{1}{2}\left(\VKet{0}
+
\sqrt{2}\VKet{2}+\VKet{4}\right)\\
&\HKet{2}
\longmapsto
\frac{1}{\sqrt{2}}\left(\VKet{0}
-
\VKet{4}\right)\\
&\HKet{4}
\longmapsto
\frac{1}{2}\left(\VKet{0}
-
\sqrt{2}\VKet{2}+\VKet{4}\right)
\end{align}

Thus we have
\begin{equation}
\begin{cases}
    x_\hexagon = \frac{1}{2}(x_\Delta + \sqrt{2}y_\Delta + z_\Delta)\\
    y_\hexagon = \frac{1}{\sqrt{2}}(x_\Delta - z_\Delta)\\
    z_\hexagon = \frac{1}{2}(x_\Delta - \sqrt{2}y_\Delta + z_\Delta)
\end{cases}
\end{equation}

Using the dictionary between the statistical model and the strange correlator, we obtain
\begin{equation}
    J_\hexagon= \frac{1}{4}\ln \frac{e^{4J_\Delta}+2e^{2J_\Delta-2K_\Delta}+1}{e^{4J_\Delta}-2e^{2J_\Delta-2K_\Delta}+1}, \quad K_\hexagon
= \frac{1}{4}\ln
\frac{(e^{4J_\Delta}+1)^2-4e^{4J_\Delta-4K_\Delta}}
{(e^{4J_\Delta}-1)^2}.
\end{equation}
These relations agree with the known Ashkin–Teller duality transformation obtained from the Fourier transform of the Boltzmann weights~\cite{Huang2013hintermann}. Combining this duality with the equal-distance condition, we obtain the three critical lines of the honeycomb Ashkin–Teller model presented in the main text.

\subsection{Mapping for kagome Ashkin-Teller model}
\label{app:kagome-at-mapping}
\subsubsection{Module-bubble ansatz and statistical mapping}
In the Appendix~\ref{App:kagome-to-triangle}, we explain the duality from the AT model on the kagome lattice to that on the triangular lattice, with different sets of couplings and three-body interaction on the upward and downward triangles. In this section, we will present the detailed model mapping from the strange correlator formalism to the modified triangular lattice. 

For each triangle orientation $s\in\{\Delta,\nabla\}$, we consider the local statistical weight on the triangular lattice
\begin{equation}
 W_s(g_1,g_2,g_3)=\mathcal N_s
 \exp\bigl(J_s A_f+K_s B_f+M_s\Delta_f\bigr),
 \label{eq:kagome-at-triangle-weight}
\end{equation}
where $g_i=(\sigma_i,\tau_i)$ with $\sigma_i,\tau_i=\pm1$, and
\begin{equation}
\begin{aligned}
 A_f&=\sum_{\langle ij\rangle\subset f}
       (\sigma_i\sigma_j+\tau_i\tau_j),\\
 B_f&=\sum_{\langle ij\rangle\subset f}
       \sigma_i\sigma_j\tau_i\tau_j,\qquad
 \Delta_f=\delta_{g_1g_2}\delta_{g_2g_3}.
\end{aligned}
\end{equation}
The sums run over the three edges $(1,2)$, $(2,3)$, and $(3,1)$ of the triangle $f$.
The labels $\Delta$ and $\nabla$ denote upward and downward triangles, respectively. $J_s$ and $K_s$ are the couplings and $M_s$ is the three-body interaction. $\mathcal N_s$ is a configuration-independent normalization.

To match with the statistical model, we use the Frobenius algebras
\begin{equation}
 \A_0=0,\qquad \A_1=0\oplus4,\qquad \A_2=0\oplus2\oplus4
\end{equation}
in $A_5$, with the common module $M=2$~\cite{2D_CFT_Factory}. Their quantum dimensions are
\begin{equation}
 d_{\A_0}=1,\qquad d_{\A_1}=2,\qquad d_{\A_2}=4,\qquad d_M=2.
\end{equation}
Each algebra half-edge of orientation $s$ carries $x_s\ket{\A_0}+y_s\ket{\A_1}+z_s\ket{\A_2}$, which can be decomposed into simple object channels $x_s'\ket{0}+ y_s'\ket{2} + z_s'\ket{4}$, where
\begin{equation}
 x_s'=x_s+y_s+z_s,\qquad
 y_s'=2^{1/4}z_s,\qquad
 z_s'=y_s+z_s,
 \label{eq:kagome-at-halfedge-map}
\end{equation}

\begin{figure}[htbp]
\centering
\resizebox{0.65\columnwidth}{!}{%
\begin{tikzpicture}[
  >=stealth,
  every node/.style={font=\scriptsize,inner sep=1pt},
  ewregion/.style={
    draw=black!80,line width=.65pt,
    dash pattern=on 2.5pt off 1.7pt
  }
]

\def\EWOverviewLattice#1{%
  \def\EWTriR{.19}
  \def\EWCellR{1.05}
  \def\EWOuterL{.30}
  \def\EWBubbleR{.115}

  \pgfmathsetmacro{\EWOuterR}{
    \EWCellR+\EWTriR+\EWOuterL}
  \pgfmathsetmacro{\EWEdgeL}{
    \EWCellR-2*\EWTriR}
  \pgfmathsetmacro{\EWNear}{
    .5-\EWBubbleR/\EWEdgeL}
  \pgfmathsetmacro{\EWFar}{
    .5+\EWBubbleR/\EWEdgeL}

  \foreach \k in {0,...,5}{%
    \pgfmathsetmacro{\ang}{90-60*\k}
    \begin{scope}[
      shift={(\ang:\EWCellR)},rotate=\ang
    ]
      \coordinate (ewO\k) at (0:\EWTriR);
      \coordinate (ewA\k) at (120:\EWTriR);
      \coordinate (ewB\k) at (240:\EWTriR);
    \end{scope}
    \coordinate (ewT\k) at (\ang:\EWOuterR);
  }

  \foreach \k in {0,...,5}{%
    \pgfmathtruncatemacro{\EWNext}{mod(\k+1,6)}

    \ifnum#1=1
      \draw[algebra]
        (ewB\k)--($(ewB\k)!\EWNear!(ewA\EWNext)$);
      \draw[algebra]
        ($(ewB\k)!\EWFar!(ewA\EWNext)$)--(ewA\EWNext);
      \draw[module]
        ($(ewB\k)!.5!(ewA\EWNext)$)
        circle[radius=\EWBubbleR];
    \else
      \draw[algebra] (ewB\k)--(ewA\EWNext);
      \fill[black]
        ($(ewB\k)!.5!(ewA\EWNext)$)
        circle[radius=1.5pt];
    \fi

    \draw[algebra] (ewO\k)--(ewT\k);
    \draw[module]
      (ewO\k)--(ewA\k)--(ewB\k)--cycle;

    \pgfmathsetmacro{\ang}{90-60*\k}
    \ifnum#1=1
      \begin{scope}[
        shift={(ewT\k)},rotate={\ang-90}
      ]
        \draw[module]
          (90:\EWBubbleR) ++(180:\EWBubbleR)
          arc[start angle=180,end angle=360,
              radius=\EWBubbleR];
      \end{scope}
    \else
      \fill[black] (ewT\k) circle[radius=1.5pt];
    \fi
  }
}

\begin{scope}
  \EWOverviewLattice{1}
\end{scope}

\begin{scope}[shift={(5.35,0)}]
  \EWOverviewLattice{2}

  \foreach \ang in {30,-30}{
    \draw[ewregion]
      (\ang:1.05) circle[radius=.56];
  }

  \node[anchor=west] at (1.56,.525) {$\Delta$};
  \node[anchor=west] at (1.56,-.525) {$\nabla$};
\end{scope}

\draw[->,line width=.75pt]
  (1.96,0)--(3.39,0)
  node[midway,above=3pt,align=center]
  {Contract\\bubbles};

\node[anchor=north,align=center]
  at (0,-1.79)
  {Generic modified lattice};

\node[anchor=north,align=center]
  at (5.35,-1.79)
  {Modified lattice\\for Kagome AT};

\end{tikzpicture}%
}
\caption{The modified lattice before and after
contracting the module bubbles.}
\label{fig:kagome-lattice-bubble-contraction}
\end{figure}
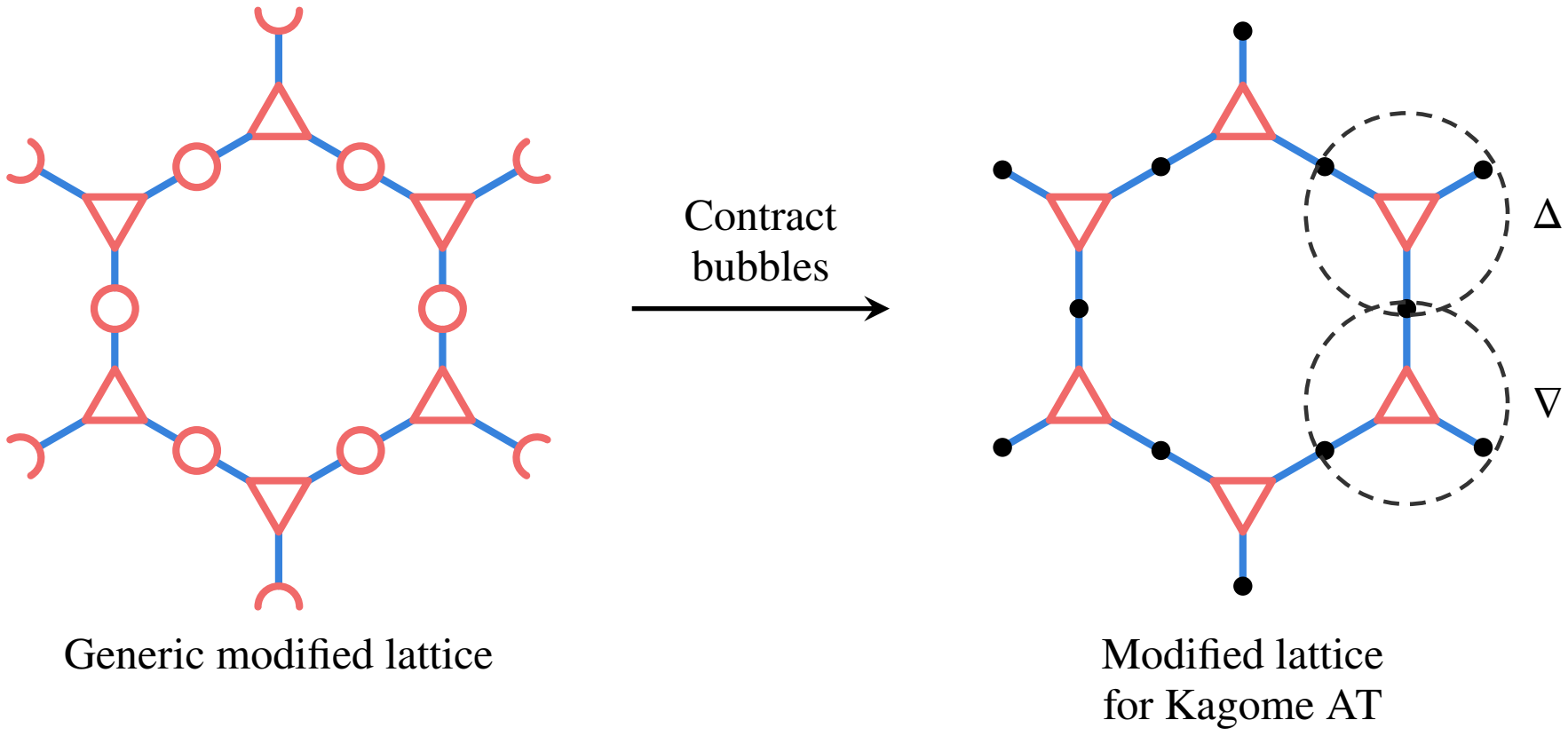

The two half-edges on each algebra edge are connected by a bubble of the common
module $M$, as in the Potts/RSOS construction. Specifically, we contract the module bubble on each algebra edge as shown in Fig.~\ref{fig:kagome-lattice-bubble-contraction}. The black dot at the center of the algebra edge represents the inclusion map. We will map the three-legged local tensors in the dashed circles to the AT model local weights on upward and downward triangles respectively. The mapping is the same as the triangular AT model mapping given in the Appendix~\ref{App:triangular-AT-mapping}, with an overall three-body interaction. The statistical coupling dictionary is
\begin{equation}
 J_s=\frac14\ln\frac{x_s'}{z_s'},\qquad
 K_s=-\frac12\ln\frac{y_s'}{2^{1/4}\sqrt{x_s'z_s'}},\qquad
\end{equation}
with the three-body interaction at the simple-object level as
\begin{equation}
 \phi_s'(e_1,e_2,e_3)=
 \begin{cases}
  e^{M_s},&(e_1,e_2,e_3)=(0,0,0),\\
  1,&\text{otherwise},
 \end{cases}
 \qquad e_a\in\{0,2,4\}.
\end{equation}
It multiplies the $(0,0,0)$ channel by $\eta_s\coloneqq e^{M_s}$ and leaves the other channels
unchanged. Since $\A_0=0$, the corresponding algebra-level factor is
\begin{equation}
 \phi_s(i,j,k)=
 \begin{cases}
  \displaystyle 1+\frac{(e^{M_s}-1)(x_s')^3}{x_s^3},
       &(i,j,k)=(0,0,0),\\[6pt]
  1,&\text{otherwise},
 \end{cases}
 \label{eq:kagome-at-interaction-factor}
\end{equation}
for $x_s\ne0$. Equivalently, the weighted triangle coefficient is
\begin{equation}
 T_s(i,j,k)=w_{s,i}w_{s,j}w_{s,k}
       +(e^{M_s}-1)(x_s')^3\delta_{i0}\delta_{j0}\delta_{k0},
 \label{eq:kagome-at-weighted-triangle}
\end{equation}
where $(w_{s,0},w_{s,1},w_{s,2})=(x_s,y_s,z_s)$

\subsubsection{Calculation details of the equal-distance condition}

We explain the calculation details of the equal-distance condition in the kagome AT case. We first expand the boundary tensor in its six algebra labels using the weighted
triangle coefficients $T_{\nabla}$ and $T_{\Delta}$, and then contract the three module bubbles.
The resulting block has the same form as the triangular equal-distance block,
with the common factor $d_M^3$ kept explicit.

\begin{center}
\begin{minipage}{\linewidth}
\centering
\begingroup
\tikzset{atmeetlabel/.style={font=\scriptsize,text=AlgBlue,inner sep=.8pt}}
\def\ATMeetSplit#1#2#3#4#5#6{%
  \def\ATriR{.34}\def\AJoinR{1.12}\def\AEndR{1.90}\def\AForkL{.34}
  \draw[module] (90:\ATriR)--(210:\ATriR)--(330:\ATriR)--cycle;
  \foreach \ang in {90,210,330}{%
    \draw[algebra] (\ang:\ATriR)--(\ang:\AEndR);
    \fill[black] (\ang:\AJoinR) circle[radius=1.5pt];
    \draw[module] (\ang:\AEndR)
      ++({\ang-30}:\AForkL)--(\ang:\AEndR)--++({\ang+30}:\AForkL);
  }
  \path (90:\ATriR)--(90:\AJoinR)
    node[atmeetlabel,pos=.5,right=1pt] {$#1$};
  \path (90:\AJoinR)--(90:\AEndR)
    node[atmeetlabel,pos=.5,right=1pt] {$#2$};
  \path (210:\ATriR)--(210:\AJoinR)
    node[atmeetlabel,pos=.5,above left=1pt] {$#3$};
  \path (210:\AJoinR)--(210:\AEndR)
    node[atmeetlabel,pos=.5,above left=1pt] {$#4$};
  \path (330:\ATriR)--(330:\AJoinR)
    node[atmeetlabel,pos=.5,above right=1pt] {$#5$};
  \path (330:\AJoinR)--(330:\AEndR)
    node[atmeetlabel,pos=.5,above right=1pt] {$#6$};
}
\def\ATMeetBare#1#2#3{%
  \def\ATriR{.34}\def\AEndR{1.52}\def\AForkL{.34}
  \draw[module] (90:\ATriR)--(210:\ATriR)--(330:\ATriR)--cycle;
  \draw[algebra] (90:\ATriR)--(90:\AEndR)
    node[atmeetlabel,pos=.5,right=1pt] {$#1$};
  \draw[algebra] (210:\ATriR)--(210:\AEndR)
    node[atmeetlabel,pos=.5,above left=1pt] {$#2$};
  \draw[algebra] (330:\ATriR)--(330:\AEndR)
    node[atmeetlabel,pos=.5,above right=1pt] {$#3$};
  \foreach \ang in {90,210,330}{%
    \draw[module] (\ang:\AEndR)
      ++({\ang-30}:\AForkL)--(\ang:\AEndR)--++({\ang+30}:\AForkL);
  }
}
\(\displaystyle
 |\Omega\rangle=\vcenter{\hbox{%
 \begin{tikzpicture}[scale=.8]
 \ATMeetSplit{\sum_i w_{\nabla,i}\A_i}{\sum_i w_{\Delta,i}\A_i}
             {\sum_j w_{\nabla,j}\A_j}{\sum_j w_{\Delta,j}\A_j}
             {\sum_k w_{\nabla,k}\A_k}{\sum_k w_{\Delta,k}\A_k}
 \end{tikzpicture}}}
\)
\par\medskip
\begin{tikzpicture}[scale=.8,>=stealth]
  \def\ATriR{.34}\def\AJoinR{1.22}\def\AEndR{2.10}\def\AForkL{.34}
  \begin{scope}[shift={(-3.4,0)}]
    \draw[module] (90:\ATriR)--(210:\ATriR)--(330:\ATriR)--cycle;
    \foreach \ang/\legnum/\normal in {90/1/0,210/2/120,330/3/60}{%
      \draw[algebra] (\ang:\ATriR)--(\ang:\AEndR);
      \fill[black] (\ang:\AJoinR) circle[radius=1.5pt];
      \draw[module] (\ang:\AEndR)
        ++({\ang-30}:\AForkL)--(\ang:\AEndR)--++({\ang+30}:\AForkL);
      \ifnum\legnum=1
        \node[atmeetlabel,anchor=west] at ($(\ang:.78)+(0:.10)$)
          {$\A_{j_{\legnum-}}$};
        \node[atmeetlabel,anchor=west] at ($(\ang:1.66)+(0:.10)$)
          {$\A_{j_{\legnum+}}$};
      \else
        \node[atmeetlabel,anchor=center] at ($(\ang:.78)+(\normal:.34)$)
          {$\A_{j_{\legnum-}}$};
        \node[atmeetlabel,anchor=center] at ($(\ang:1.66)+(\normal:.34)$)
          {$\A_{j_{\legnum+}}$};
      \fi
    }
  \end{scope}
  \draw[->,black,line width=.75pt] (-.70,.15)--(.70,.15);
  \begin{scope}[shift={(3.4,0)}]
    \draw[module] (90:\ATriR)--(210:\ATriR)--(330:\ATriR)--cycle;
    \foreach \ang/\legnum/\normal in {90/1/0,210/2/120,330/3/60}{%
      \draw[algebra] (\ang:\ATriR)--(\ang:\AEndR);
      \draw[module] (\ang:\AEndR)
        ++({\ang-30}:\AForkL)--(\ang:\AEndR)--++({\ang+30}:\AForkL);
      \ifnum\legnum=1
        \node[atmeetlabel,anchor=west] at ($(\ang:1.22)+(0:.12)$)
          {$\A_{\min(j_{\legnum-},j_{\legnum+})}$};
      \else
        \node[atmeetlabel,anchor=center] at ($(\ang:1.50)+(\normal:.65)$)
          {$\A_{\min(j_{\legnum-},j_{\legnum+})}$};
      \fi
    }
  \end{scope}
\end{tikzpicture}
\par
\endgroup

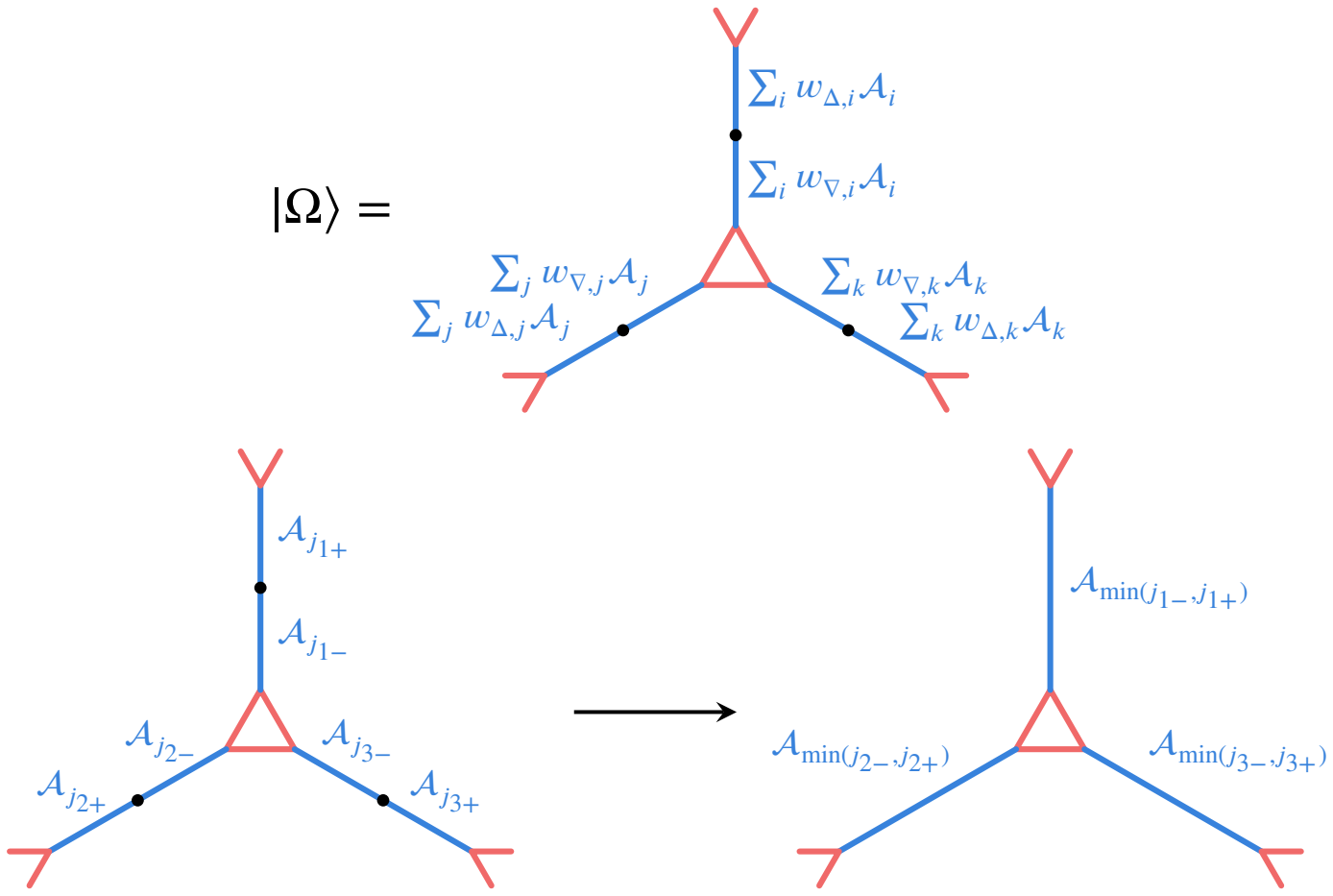
\captionof{figure}{The kagome AT boundary tensor and the reduction of a fixed
term in its algebra expansion. Blue segments carry the competing algebras,
and red circles are bubbles of the common module $M=2$.
The inner and outer half-edges carry the $\nabla$ and $\Delta$ parameters, respectively.
The weighted triangle coefficients $T_{\nabla}$ and $T_{\Delta}$ are evaluated on their respective
input triples before contraction. Removing the three dots gives the meet-algebra labels.}
\label{fig:kagome-at-meet-expansion}
\end{minipage}
\end{center}

Write $|ijk\rangle$ for the reduced six-leg block with algebra labels
$(\A_i,A_j,A_k)$. Define $\mathbf j_s=(j_{1s},j_{2s},j_{3s})$ and
$(\mathbf j_{\nabla}\wedge\mathbf j_{\Delta})_r=\min(j_{r\nabla},j_{r\Delta})$, for $r=1,2,3$.
The boundary tensor in Fig.~\ref{fig:kagome-at-meet-expansion} is
\begin{equation}
 |\Omega_{\mathrm b}\rangle=d_M^3
 \sum_{\mathbf j_{\nabla},\mathbf j_{\Delta}\in\{0,1,2\}^{3}}
 T_{\nabla}(\mathbf j_{\nabla})T_{\Delta}(\mathbf j_{\Delta})
 \,|\mathbf j_{\nabla}\wedge\mathbf j_{\Delta}\rangle.
 \label{eq:kagome-at-meet-state}
\end{equation}
All six input labels are summed independently. The factors $T_s$ include
the three-body interactions evaluated before the bubble contractions.

The meet-algebra rule combines the half-edge coefficients into
\begin{equation}
\begin{aligned}
 x&=x_{\Delta}x_{\nabla}+x_{\Delta}(y_{\nabla}+z_{\nabla})+x_{\nabla}(y_{\Delta}+z_{\Delta}),\\
 y&=y_{\Delta}y_{\nabla}+y_{\Delta}z_{\nabla}+y_{\nabla}z_{\Delta},\\
 z&=z_{\Delta}z_{\nabla}.
\end{aligned}
\label{eq:kagome-at-halfedge-join}
\end{equation}
The corresponding object coefficients satisfy
\begin{equation}
\begin{aligned}
 x'&=x+y+z=x_{\Delta}'x_{\nabla}',\\
 y'&=\sqrt2\,z=y_{\Delta}'y_{\nabla}',\\
 z'&=y+z=z_{\Delta}'z_{\nabla}'.
\end{aligned}
\label{eq:kagome-at-object-products}
\end{equation}
These products describe the coefficients of the contracted auxiliary algebra edge.

Collecting equal output labels gives
\begin{equation}
\begin{aligned}
 d_M^{-3}|\Omega_{\mathrm b}\rangle
 ={}&\sum_{i,j,k=0}^{2}C_{ijk}|ijk\rangle\\
 ={}&C_{000}|000\rangle+C_{001}|001\rangle_{\mathrm{sym}}
     +C_{002}|002\rangle_{\mathrm{sym}}\\
 &+C_{011}|011\rangle_{\mathrm{sym}}+C_{012}|012\rangle_{\mathrm{sym}}
     +C_{022}|022\rangle_{\mathrm{sym}}\\
 &+C_{111}|111\rangle+C_{112}|112\rangle_{\mathrm{sym}}
     +C_{122}|122\rangle_{\mathrm{sym}}+C_{222}|222\rangle.
\end{aligned}
\label{eq:kagome-at-orbit-expansion}
\end{equation}
Here $|ijk\rangle_{\mathrm{sym}}$ is the sum over distinct permutations,
without averaging. Each $C_{ijk}$ is the reduced coefficient of one ordered state.
Setting $\eta=\eta_{\Delta}\eta_{\nabla}$, we obtain
\begin{equation}
\begin{aligned}
 C_{000}&=x^3+(\eta-1)x'^3,
 &C_{001}&=x^2y,\\
 C_{002}&=x^2z,
 &C_{011}&=xy^2,\\
 C_{012}&=xyz,
 &C_{022}&=xz^2,\\
 C_{111}&=y^3,
 &C_{112}&=y^2z,\\
 C_{122}&=yz^2,
 &C_{222}&=z^3.
\end{aligned}
\label{eq:kagome-at-coefficients}
\end{equation}
All distinct permutations have the same coefficient. The common bubble factor
$d_M^3$ is excluded from this table and retained explicitly in
Eq.~\eqref{eq:kagome-at-meet-state}. For $\eta_{\Delta}=\eta_{\nabla}=1$, these coefficients
reduce to the products of the joined half-edge weights.

The reference tensors are the reduced triangular blocks, with normalization
\begin{equation}
 \langle ppp|ppp\rangle=d_M^5d_{A_p}^2,\qquad
 \langle\widehat A_p|=\frac{\langle ppp|}{d_M^{5/2}d_{A_p}},
 \qquad p=0,1,2.
 \label{eq:kagome-at-reference-states}
\end{equation}
The interaction factors dress $|\Omega_{\mathrm b}\rangle$ only.
Define the reduced categorical traces by
\begin{equation}
 \Phi_p(i,j,k)=\frac{\langle ppp|ijk\rangle}{d_M^5}
             =d_{A_a}d_{A_b},
 \label{eq:kagome-at-reduced-traces}
\end{equation}
where $a\le b\le c$ are the three indices $\min(p,i)$, $\min(p,j)$,
and $\min(p,k)$ arranged in increasing order.
Removing the common factor from the overlaps, we write
\begin{equation}
 D_p\coloneqq
 \frac{\langle\widehat A_p|\Omega_{\mathrm b}\rangle}{d_M^{11/2}}
 =\frac{1}{d_{A_p}}\sum_{i,j,k=0}^{2}\Phi_p(i,j,k)C_{ijk}.
 \label{eq:kagome-at-overlaps}
\end{equation}
Evaluating the sums, including all permutation multiplicities, gives
\begin{equation}
\begin{aligned}
 D_0&=\eta x'^3,\\
 D_1&=\frac{\eta x'^3+3x'z'^2}{2},\\
 D_2&=\frac{\eta x'^3+3x'z'^2+3(x'+z')y'^2}{4}.
\end{aligned}
\label{eq:kagome-at-overlaps-evaluated}
\end{equation}
The equal-distance conditions compare $D_p$ and $D_q$ for the competing
algebras $\A_p$ and $\A_q$. The common factor $d_M^3$ from the module bubbles
cancels in these comparisons, so the bubble formulation preserves the
equal-distance equations of the identity-join ansatz.

The equal-distance conditions are
\begin{equation}
\begin{split}
\A_0\text{--}\A_2:\quad
& (e^{8J}-1)^2 e^{8K}
 -4(e^{4J}+1)(e^{8J}+3)e^{4K} -4(e^{8J}+6e^{4J}+1)=0,
\\[1.2ex]
\A_0\text{--}\A_1:\quad
& e^{4K}
=\frac{2(3+2\sqrt{3})(e^{4J}+1)}
{e^{8J}+3},
\\[1.2ex]
\A_1\text{--}\A_2:\quad
& (e^{16J}-6e^{8J}-3)e^{8K}
=24e^{4J}.
\end{split}
\label{eq:app-kagome-at-phase}
\end{equation}

The Kagome-diced duality also maps these relations to corresponding
predictions for the diced Ashkin-Teller model, which are
\begin{align}
\A_0\text{--}\A_2:\quad&
e^{-8k}\cosh^2(2j)
+2e^{-6k}\cosh(2j)
\nonumber\\
&+e^{-4k}\left(2\cosh^4(2j)-2\cosh^2(2j)+1\right)
\nonumber\\
&-2\cosh^2(2j)\left(\cosh^2(2j)-1\right)
\left(2\cosh^2(2j)-1\right)=0,
\\[6pt]
\A_0\text{--}\A_1:\quad&
e^{-6k}
-2(1+\sqrt{3})\cosh^3(2j)
+(3+2\sqrt{3})\cosh(2j)=0,
\\[6pt]
\A_1\text{--}\A_2:\quad&
e^{-12k}
-3e^{-8k}\cosh^2(2j)
-4e^{-6k}\cosh^3(2j)
\nonumber\\
&-3e^{-4k}\left(2\cosh^4(2j)-2\cosh^2(2j)+1\right)
\nonumber\\
&+\cosh^2(2j)
\left(4\cosh^4(2j)-6\cosh^2(2j)+3\right)=0.
\end{align}
Here $(j,k)$ denotes the Ashkin-Teller couplings $(J_D, K_D)$ on the diced lattice.

\section{Tensor renormalization on the triangular-type lattice}
\label{app:tensor-rg}

\begin{figure*}[t]
  \centering
  \includegraphics[width=0.85\textwidth]{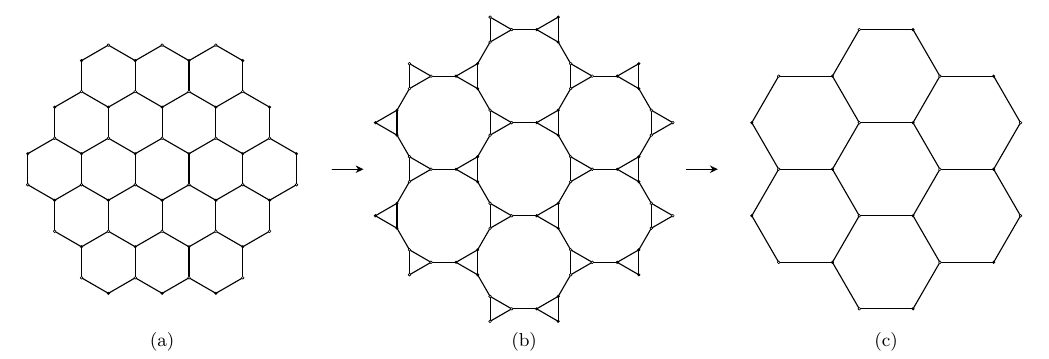}
  \caption{Tensor networks for one step of boundary retriangulation (dual to the boundary triangulations). Each trivalent vertex represents a boundary tensor. (a) Fine honeycomb lattice. (b) Intermediate lattice after the $F$-moves. (c) Coarse-grained honeycomb lattice after triangle contractions.}
  \label{fig:rg-lattice}
\end{figure*}

\begin{figure*}[t]
  \centering
  \includegraphics[width=0.85\textwidth]{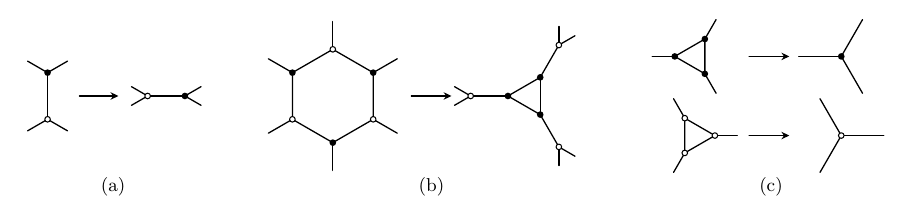}
  \caption{Local moves in the tensor network. (a) A single $F$-move reconnecting two adjacent trivalent tensors. (b) Three $F$-moves on alternating bonds of a selected hexagon. (c) Contraction of each triangle into a single trivalent tensor.}
  \label{fig:rg-local}
\end{figure*}

To compute the numerical phase diagrams, we adapt the categorical symmetry-preserving tensor network algorithm of  Ref.~\cite{2D_CFT_Factory}, which is based on Loop-TNR~\cite{Yang_2017}.
Figure~\ref{fig:rg-lattice} shows the dual graph of the SymTFT boundary retriangulation during one RG step on the honeycomb lattice. Other triangular-type lattices can also be brought into this form. Figure~\ref{fig:rg-local} shows the local moves used in these retriangulations. In both figures, each trivalent vertex represents a boundary tensor.

Figure~\ref{fig:rg-local}(a) shows an $F$-move that reconnects two adjacent trivalent tensors while keeping the four outer edges fixed, corresponding to a $2\to 2$ move on the boundary triangulation. Applying three $F$-moves to alternating bonds of each selected hexagon, as shown in Fig.~\ref{fig:rg-local}(b), transforms the fine honeycomb lattice in Fig.~\ref{fig:rg-lattice}(a) into the intermediate network of triangles and dodecagons in Fig.~\ref{fig:rg-lattice}(b). During these $2\to 2$ steps, the total bond dimension of the new edges is truncated up to $24$ while preserving the underlying categorical symmetry. The truncated local tensors are obtained by gradient-based minimization of the reconstruction error of a closed dodecagon loop.

In Fig.~\ref{fig:rg-local}(c), each triangle is contracted into a single trivalent tensor, corresponding to a $3\to 1$ move. Applying this contraction to every triangle in Fig.~\ref{fig:rg-lattice}(b) yields Fig.~\ref{fig:rg-lattice}(c), restoring the honeycomb geometry. The lattice spacing is rescaled by a factor of $\sqrt{3}$.

In each RG step, we construct periodic transfer matrices of different widths from the coarse-grained tensors and extract the central charge from their leading eigenvalues. Further details of the numerical algorithm will appear in an upcoming paper.


\clearpage
\bibliography{References.bib}

\end{document}